\documentclass[reprint,aps,pre,english,citeautoscript,floatfix]{revtex4-2}
\usepackage[T1]{fontenc}
\usepackage{textcomp}
\usepackage[utf8]{inputenc}
\usepackage{amsmath}
\usepackage{amssymb}
\usepackage{graphicx}
\usepackage{esint}
\usepackage[hidelinks]{hyperref}
\newcommand{\mfr}[2]{\left|\begin{smallmatrix}#1\\ #2 \end{smallmatrix}\right\rangle}
\usepackage{babel}
\begin{document}
\title{Exact solution of the bond-distorted Cairo pentagonal Ising model}
\author{Onofre Rojas}
\affiliation{Department of Physics, Institute of Natural Sciences, Federal University
of Lavras, 37200-900 Lavras-MG, Brazil}
\begin{abstract}
We present an exact solution of the bond-distorted Cairo pentagonal
Ising model with two inequivalent corner-decorator couplings and one
decorator-decorator coupling. By tracing over the two three-coordinated
spins in an elementary decorated plaquette, we map the model at the
level of local Boltzmann weights onto a Union-Jack representation and
directly onto a positive free-fermion eight-vertex model. The
zero-temperature phase diagram contains a ferromagnetic phase, a uniform
ferrimagnetic phase, and three compensated antiferromagnetic ground-state sectors:
one with checkerboard order and two with only subextensive degeneracy.
The finite-temperature free energy follows from the Fan-Wu solution,
and one-dimensional integral expressions are given for the internal
energy, entropy, and specific heat. The critical manifold is obtained in
parametric form for arbitrary
bond-distorted couplings, and the corner-spin order parameter
is given in closed form. The critical manifold never enters the two subextensively
degenerate sectors, which remain disordered at any finite temperature, whereas the checkerboard sector is
gauge equivalent to the ferromagnetic and ferrimagnetic phases. The bond
distortion lifts the macroscopic ground-state degeneracy of the equal-coupling
frustrated sector.

\end{abstract}
\maketitle

\section{Introduction}
\label{sec:introduction}

The Cairo pentagonal lattice has attracted sustained interest because
it provides a simple two-dimensional geometry in which inequivalent
coordination numbers, odd-membered plaquettes, and competing
interactions naturally coexist. Unlike triangular or kagome geometries,
pentagonal tilings require nonregular plaquettes, so frustration is
intertwined with bond and site inequivalence from the outset. This
makes the Cairo lattice a useful setting for testing, with exact lattice
methods, how bond distortions modify the local balance of
competing interactions.

The main experimental motivation is the $\mathrm{Fe}^{3+}$ network in
\(\mathrm{Bi_{2}Fe_{4}O_{9}}\), which realizes a distorted magnetic
Cairo-type pentagonal lattice and displays a noncollinear antiferromagnetic
state associated with geometric frustration \citep{cairo}. Subsequent
work showed that a realistic description of this compound involves
several inequivalent exchange paths, both in the plane and between
planes \citep{pchelkina}, while the antiferromagnetic Heisenberg model
on the ideal Cairo lattice already shows competing classical and quantum
phases \citep{rouso}. Recent neutron-scattering work has further
refined the spin Hamiltonian of \(\mathrm{Bi_{2}Fe_{4}O_{9}}\) by
including anisotropies needed to describe the measured spin-wave
spectrum \citep{lenander}. Lattice-dynamical calculations and Raman
measurements on antiferromagnetic \(\mathrm{Bi_{2}Fe_{4}O_{9}}\) have
also been reported \citep{Iliev}, with related experimental studies in
Refs. \citep{Liu,KJin}. A related Cairo pentagonal magnet,
\(\mathrm{Bi_4Fe_5O_{13}F}\), shows how anisotropy and interlayer
couplings can further modify the magnetic ordering of pentagonal
networks \citep{tsirlin}. Beyond magnetic oxides, Cairo-type geometries
appear in other contexts, including hard-core boson models
\citep{cairo-hubb} and layered molecular materials \citep{Shengming}.

Exact solutions of two-dimensional lattice models remain valuable
because they provide benchmarks for critical behavior and thermodynamic
singularities. After Onsager's solution of the square-lattice Ising
model \citep{on}, exact results were obtained for several other
two-dimensional lattices, including the triangular, honeycomb, kagome,
bathroom-tile, Union-Jack, and square-kagome lattices
\citep{gr,ho,sy,uti,va,sun,fisher,wannier}. Pentagonal geometries are less common
among exactly solved Ising models, but they are particularly useful
for studying the interplay between frustration, lattice topology, and
inequivalent coordination sectors. Waldor et al. \citep{wal} used transfer-matrix methods to solve
an Ising model on a pentagonal lattice related to Penrose-type geometries. Urumov later considered the Ising
model on the Cairo pentagonal lattice and mapped it onto the Union-Jack
lattice by a decoration transformation \citep{uru}. The frustrated
Ising model on the Cairo lattice, including its finite-temperature
thermodynamics and phase behavior, was further analyzed in Ref.
\citep{moises}.
Related decoration transformations and exact studies of mixed-spin,
frustrated, and decorated lattice models provide further methodological
precedents \citep{phys-A-09,strecka-pla,strecka-mixd,loh,
strecka-triang,our-4-6-latt}.

In this work we extend those results to a Cairo pentagonal Ising
model with one \(\sigma-\sigma\) coupling, \(J_0\), and two inequivalent
\(\sigma-s\) couplings, \(J_1\) and \(J_2\). This is the minimal
bond-distorted extension of the exactly solvable Cairo Ising model and
the natural Ising analogue of the inequivalent exchange paths emphasized
in microscopic and experimental studies of Cairo materials. The solution
is obtained by a direct decoration
transformation \citep{ono}, which maps the decorated plaquette, at the
level of local Boltzmann weights, onto a Union-Jack representation and
directly onto a positive free-fermion eight-vertex model. The resulting
weights obey the free-fermion condition and can therefore be treated
using the Fan-Wu solution \citep{Fan-wu,ch}.
When $|J_1|\neq|J_2|$ and $J_0\neq0$, the free-fermion kernel acquires an additional sine contribution
associated with the difference between the two mixed vertex weights. The distortion also lifts the macroscopic
ground-state degeneracy of the equal-coupling frustrated sector, leaving
two compensated sectors with only subextensive degeneracy, which remain
disordered at any finite temperature. The checkerboard antiferromagnetic
sector, in turn, is gauge equivalent to the ferromagnetic and ferrimagnetic
phases.

\section{Bond-distorted Cairo pentagonal Ising model}
\label{sec:model}

Inspired by the $\mathrm{Fe}^{3+}$ lattice structure of the compound
$\mathrm{Bi_{2}Fe_{4}O_{9}}$, which is accurately described by a
magnetic Cairo-type pentagonal lattice \citep{cairo}, we consider
a Cairo pentagonal lattice with two inequivalent \(\sigma-s\) couplings.
The lattice is planar and consists of distorted pentagons
arranged in a checkerboard-like pattern. Further structural details
of this lattice can be found in Refs. \citep{uru,moises}.

\begin{figure}[t]
\begin{centering}
\includegraphics{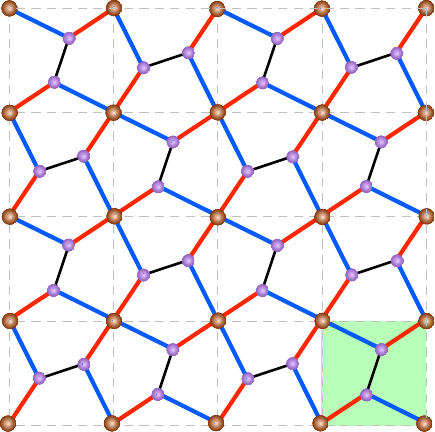}
\par\end{centering}
\caption{\label{fig:pent-latt}Schematic representation of the bond-distorted Cairo
pentagonal lattice. Black lines denote the interaction $J_{0}$
between neighboring three-coordinated spins, while red ($J_{1}$)
and blue ($J_{2}$) lines indicate the two inequivalent interactions
between three- and four-coordinated spins.}
\end{figure}

The Hamiltonian contains one interaction between nearest-neighbor
three-coordinated spins and two inequivalent interactions between the
three- and four-coordinated sublattices:
\begin{equation}
H=-J_{0}\sum_{\langle i,i'\rangle}\sigma_{i}\sigma_{i'}-\sum_{\langle i,j\rangle_{1}}J_{1}\sigma_{i}s_{j}-\sum_{\langle i,j'\rangle_{2}}J_{2}\sigma_{i}s_{j'}.\label{eq:hmt-1}
\end{equation}
In this expression, $\langle i,i'\rangle$ denotes nearest-neighbor
pairs of $\sigma=\pm1$ spins, while $\langle i,j\rangle_{1}$ and $\langle i,j'\rangle_{2}$
denote two geometrically inequivalent sets of nearest-neighbor bonds
between a $\sigma$ spin and neighboring $s=\pm1$ spins. The coupling
constants $J_{1}$ and $J_{2}$ therefore distinguish two different
types of $\sigma-s$ interactions associated with the inequivalent
edges of the pentagonal tiling.

Each $\sigma$ spin has
coordination number three: it interacts with one neighboring $\sigma$
spin through the coupling $J_{0}$, and with two neighboring $s$
spins through bonds $J_{1}$ and $J_{2}$. Conversely, each $s$ spin
has coordination number four and is connected to four neighboring
$\sigma$ spins belonging to adjacent plaquettes, according to the
connectivity illustrated schematically in Fig. \ref{fig:pent-latt}.
For clarity, we refer below to the $s$ variables as corner spins and
to the $\sigma$ variables as three-coordinated spins.

The Hamiltonian of the Cairo pentagonal Ising model was first
discussed by Urumov \citep{uru} and later investigated in
Ref. \citep{moises}.

\section{Zero-temperature ground states and phase diagram}
\label{sec:ground-states}

In this section we determine the ground-state phase diagram of the
Hamiltonian \eqref{eq:hmt-1} in the zero-temperature limit. Since the
Hamiltonian can be decomposed into local plaquette contributions, the
ground-state phase diagram follows from comparing plaquette energies
subject to the global compatibility constraints imposed by the lattice
structure.

\subsection{Ground-state configuration magnetization}
\label{sec:configuration-magnetization}

Before discussing the ground states, it is convenient to define the
configuration magnetization used to classify the zero-temperature
phases. Each elementary plaquette contains four corner spins \(s\),
shared among neighboring plaquettes, and two three-coordinated spins,
\(\sigma\) and \(\tilde{\sigma}\). For a single representative plaquette
we define the local quantities
\begin{equation}
M_0^{(p)}
=
\frac{s_1+s_2+s_3+s_4}{4},
\qquad
M_1^{(p)}
=
\frac{\sigma+\tilde{\sigma}}{2}.
\label{eq:local-plaquette-magnetizations}
\end{equation}
The corresponding bulk sublattice magnetizations are lattice averages,
\begin{equation}
M_0=\frac{1}{N_s}\sum_i s_i,
\qquad
M_1=\frac{1}{N_\sigma}\sum_i\sigma_i,
\label{eq:bulk-sublattice-magnetizations}
\end{equation}
with \(N_s=N_p\) and \(N_\sigma=2N_p\), where \(N_p\) is the number of
elementary plaquettes. The uniform magnetization per lattice site is
\begin{equation}
M=\frac{M_0+2M_1}{3}.
\label{eq:bulk-magnetization}
\end{equation}
The local values \(M_0^{(p)}\) and \(M_1^{(p)}\) may alternate between
neighboring rotated plaquettes and therefore do not, by themselves,
determine the bulk magnetization.
Because each ordered state is accompanied by the globally reversed
state, the phase magnetizations quoted below are the absolute values
of the corresponding signed configuration magnetization \(M\).

This definition allows a simple characterization of the magnetic phases
that appear in the ground-state phase diagram.

\subsection{Elementary plaquette ground states}
\label{sec:plaquette-ground-states}

Since the Hamiltonian can be decomposed into elementary-plaquette
contributions, the zero-temperature phase diagram follows from the
compatible minima of the plaquette energy. We consider the elementary
plaquette indicated by the green square in Fig. \ref{fig:pent-latt},
whose plaquette Hamiltonian is
\begin{equation}
H_{p}=-J_{0}\sigma\tilde{\sigma}-J_{1}(\sigma s_{1}+\tilde{\sigma}s_{3})-J_{2}(\sigma s_{2}+\tilde{\sigma}s_{4}).\label{eq:pa}
\end{equation}
Here $\sigma,\tilde{\sigma}=\pm1$ denote the three-coordinated spins and $s_{i}=\pm1$
represent the corner spins. A plaquette configuration will be represented
as
\begin{equation}
\mfr{s_{2}{}_{\sigma}s_{1}}{s_{3}{}^{\tilde{\sigma}}s_{4}},\qquad\sigma,\tilde{\sigma},s_{j}=\pm1.
\label{eq:plaquette-state-notation}
\end{equation}
Since the Hamiltonian \eqref{eq:hmt-1} is invariant under global spin inversion, configurations
related by simultaneous reversal of all spins correspond to the same
physical phase. It is therefore sufficient to consider inequivalent
plaquette configurations.

In the comparisons below, we retain only plaquette sectors that can be
extended consistently over the full Cairo lattice. Appendix~\ref{app:global-ground-states} first
uses the exact zero-temperature limit of the free energy to show that
the energy branches listed below are complete. It then constructs
explicit periodic spin patterns realizing each selected branch while
keeping all shared corner spins consistently matched. On a phase
boundary, different compatible patterns may become degenerate and may
generate mixed or aperiodic ground states, but no configuration can
have an energy below the exact minimum.

\subsubsection{Ferromagnetic phase}

The fully aligned configuration corresponds to the ferromagnetic plaquette
state
\begin{equation}
|\mathrm{FM}\rangle=\mfr{s_{2}{}_{\sigma}s_{1}}{s_{3}{}^{\tilde{\sigma}}s_{4}}=\mfr{+_{+}+}{+^{+}+},
\end{equation}
in which all spins are parallel. The ground state of the pentagonal
lattice is obtained by assembling these plaquettes throughout the
tiling. The corresponding ground-state energy, measured per elementary
plaquette, is

\begin{equation}
E_{\mathrm{FM}}=-J_{0}-2J_{1}-2J_{2}.
\label{eq:efm}
\end{equation}
Since all spins are parallel in this configuration, the magnetization
reaches its maximal value, $M_{\mathrm{FM}}=1$.

\subsubsection{Uniform ferrimagnetic phase}

Another uniform configuration corresponds to the ferrimagnetic plaquette
state
\begin{equation}
|\mathrm{FIM}\rangle=\mfr{+_{-}+}{+^{-}+}.
\end{equation}
In this configuration the four corner spins remain parallel, while
the three-coordinated spins are antiparallel to them. Using the
plaquette Hamiltonian, the corresponding ground-state energy per
elementary plaquette is
\begin{equation}
E_{\mathrm{FIM}}=-J_{0}+2J_{1}+2J_{2}.
\label{eq:efim}
\end{equation}
Since the four corner spins are aligned while the two three-coordinated spins
are opposite to them, the representative plaquette shown above has
$M=-1/3$. The globally reversed representative has $M=+1/3$; therefore
the phase magnetization quoted in the phase diagram is
$|M_{\mathrm{FIM}}|=\frac{1}{3}$.

\subsubsection{\texorpdfstring{Antiferromagnetic phase \({\rm AF}_1\)}{Antiferromagnetic phase AF1}}

Two inequivalent plaquette configurations give rise to the
\({\rm AF}_1\) sector, with the corresponding plaquette energies
\begin{alignat}{2}
\varepsilon_{1}= & -J_{0}-2J_{1}+2J_{2} & \quad & |{\rm AF}_{1}\rangle=\mfr{-_{+}+}{+^{+}-}.\\
\bar{\varepsilon}_{1}= & -J_{0}+2J_{1}-2J_{2} & \quad & |\overline{{\rm AF}}_{1}\rangle=\mfr{+_{+}-}{-^{+}+}.
\end{alignat}
The ground state of the pentagonal lattice is obtained by assembling
these plaquettes with the appropriate compatibility conditions,
described explicitly in Appendix~\ref{app:global-ground-states}. The
corresponding energies per elementary plaquette read

\begin{alignat}{1}
E_{{\rm AF}_{1}}= & -J_{0}-2J_{1}+2J_{2},\\
E_{\overline{{\rm AF}}_{1}}= & -J_{0}+2J_{1}-2J_{2}.
\end{alignat}
The barred and unbarred antiferromagnetic sectors have the same
bulk magnetization but are distinct bond-selected ordered sectors.

The representative plaquette has a nonzero local moment. In the
globally compatible configuration, however, the corner spins form a
checkerboard pattern and the parallel \(\sigma\)-spin pairs alternate
between neighboring plaquettes. Both sublattice averages therefore
vanish, \(M_0=M_1=0\), and the uniform bulk magnetization is
\(M_{{\rm AF}_1}=0\).
This compensated value does not imply the absence of order. The appropriate
staggered order parameter for the corner-spin checkerboard sector is,
for example,
\begin{equation}
\mathcal{M}_{\mathrm{AF}_1}^{(s)}
=
\frac{1}{N_p}
\sum_{m,n}
(-1)^{m+n}\langle s_{mn}\rangle .
\label{eq:AF1-checkerboard-order}
\end{equation}
The thermal transition associated with this sector is therefore
\(\mathcal{M}_{\mathrm{AF}_1}^{(s)}\neq0\to \mathcal{M}_{\mathrm{AF}_1}^{(s)}=0\), while the
uniform magnetization remains zero on both sides of the transition.

 By the gauge transformation of Sec.~\ref{sec:gauge},
$\mathcal{M}_{\mathrm{AF}_1}^{(s)}$ is the image of the uniform corner-spin
magnetization $\langle s\rangle$ of the FM or FIM sector.

\subsubsection{\texorpdfstring{Antiferromagnetic ground-state sector \({\rm AF}_2\)}{Antiferromagnetic ground-state sector AF2}}

Two inequivalent plaquette configurations give rise to the
\({\rm AF}_2\) sector, with the corresponding plaquette energies

\begin{alignat}{2}
\varepsilon_{2}= & 2J_{2}+J_{0} & \quad & |{\rm AF}_{2}\rangle=\mfr{-_{+}+}{+^{-}+}.\\
\bar{\varepsilon}_{2}= & -2J_{2}+J_{0} &  & |\overline{{\rm AF}}_{2}\rangle=\mfr{+_{+}+}{+^{-}-}.
\end{alignat}
The ground state of the pentagonal lattice is obtained by assembling
these plaquettes with the appropriate compatibility conditions,
described explicitly in Appendix~\ref{app:global-ground-states}. The
corresponding energies per elementary plaquette read

\begin{alignat}{1}
E_{{\rm AF}_{2}}= & J_{0}+2J_{2},\\
E_{\overline{{\rm AF}}_{2}}= & J_{0}-2J_{2}.
\end{alignat}

In the globally compatible \({\rm AF}_2\) configuration, the two
three-coordinated spins of each plaquette are antiparallel, while the
corner-spin pattern alternates along one diagonal direction. The
diagonal alternation produces equal numbers of up and down corner spins.
Therefore \(M_1=0\), \(M_0=0\), and \(M_{{\rm AF}_2}=0\). The explicit
lattice construction is presented in Appendix~\ref{app:global-ground-states}.

\subsubsection{\texorpdfstring{Antiferromagnetic ground-state sector \({\rm AF}_3\)}{Antiferromagnetic ground-state sector AF3}}

Another pair of inequivalent plaquette configurations generates the
\({\rm AF}_3\) sector, with plaquette energies

\begin{alignat}{2}
\varepsilon_{3}= & J_{0}-2J_{1} & \quad & |{\rm AF}_{3}\rangle=\mfr{+_{-}-}{+^{+}+}.\\
\bar{\varepsilon}_{3}= & J_{0}+2J_{1} & \quad & |\overline{{\rm AF}}_{3}\rangle=\mfr{+_{+}-}{+^{-}+}.
\end{alignat}
As in the previous cases, the ground-state lattice configurations
are obtained by assembling these plaquettes with the appropriate
compatibility conditions given in Appendix~\ref{app:global-ground-states}.
The corresponding elementary-plaquette energies read

\begin{alignat}{1}
E_{{\rm AF}_{3}}= & J_{0}-2J_{1},\\
E_{\overline{{\rm AF}}_{3}}= & J_{0}+2J_{1}.
\end{alignat}

The \({\rm AF}_3\) ground-state sector is the \(90^\circ\)-rotated counterpart of
\({\rm AF}_2\), with the roles of the \(J_1\) and \(J_2\) bond families
interchanged. The two three-coordinated spins remain antiparallel, and
the compatible corner-spin modulation contains equal numbers of up and
down spins. Hence \(M_0=M_1=0\) and \(M_{{\rm AF}_3}=0\).

\begin{figure}[t]
\includegraphics[scale=0.55]{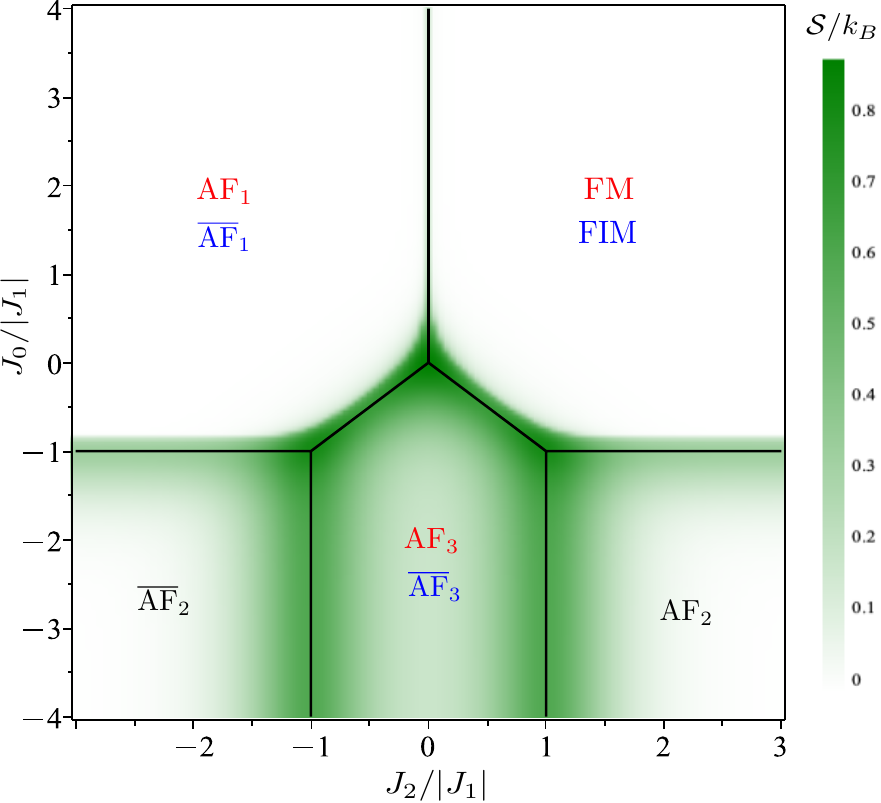}\caption{\label{fig:Ph-dgm}Ground-state phase diagram of the bond-distorted
Cairo pentagonal Ising model at zero temperature in the parameter plane
$(J_{2}/|J_{1}|,\,J_{0}/|J_{1}|)$. The lines and phase labels show the
ground-state diagram for $J_{1}=1$ (red phase labels) and $J_{1}=-1$
(blue phase labels). The green background shows the finite-temperature
reduced entropy \(\mathcal S/k_{\mathrm B}\) per elementary plaquette
at $T/|J_{1}|=0.5$.}
\end{figure}

The set of candidate ground-state energies is
\begin{equation}
\begin{aligned}
\mathcal E=\{&
E_{\rm FM},E_{\rm FIM},E_{{\rm AF}_1},
E_{\overline{{\rm AF}}_1},
E_{{\rm AF}_2},E_{\overline{{\rm AF}}_2},
\\
&
E_{{\rm AF}_3},E_{\overline{{\rm AF}}_3}\}.
\end{aligned}
\label{eq:energy-set}
\end{equation}
The phase boundaries shown in Fig.~\ref{fig:Ph-dgm} are obtained by
equating pairs of energies in \(\mathcal E\). The distinct degeneracy
surfaces in the full coupling space \((J_0,J_1,J_2)\) are
\begin{align}
&J_1=0,\qquad J_2=0,\qquad J_1=\pm J_2,
\nonumber\\
&J_0=\pm 2J_1,\qquad J_0=\pm 2J_2,
\nonumber\\
&J_0=\pm(J_1+J_2),\qquad J_0=\pm(J_1-J_2).
\label{eq:gs-boundary-lines}
\end{align}
For fixed nonzero \(J_1\), these surfaces reduce to straight lines in
the \((J_2,J_0)\) plane. Only the segments for which the two degenerate
sectors are also minimal with respect to all other entries in
\(\mathcal E\) appear as actual phase boundaries.
The residual entropy on these zero-temperature interfaces is obtained
from the zero-temperature limit of the exact free energy and is
summarized in Table~\ref{tab:residual-entropy}.

The ground state of the system is determined by the lowest energy branch
that can be realized by a globally compatible lattice configuration.
The completeness of the energy branches and the realizability of the
corresponding ordered sectors are demonstrated in
Appendix~\ref{app:global-ground-states}. The phase boundaries therefore
follow from degeneracy conditions between globally extendable branches,
which define linear relations among the coupling parameters.

The resulting ground-state phase diagram is shown in Fig. \ref{fig:Ph-dgm}
in the parameter plane $(J_{2}/|J_{1}|,\,J_{0}/|J_{1}|)$. The stable
ground states are FM, FIM, \({\rm AF}_{1}\), \({\rm AF}_{2}\), and
\({\rm AF}_{3}\), whose representative plaquette configurations were
introduced above.
The horizontal and inclined zero-temperature boundaries generate a
relatively narrow enhanced-entropy strip with a well-defined upper
edge, whereas the vertical boundaries mainly produce broader diffuse
entropy spots associated with local competition between nearby
plaquette sectors. This distinction motivates the finite-temperature
cuts analyzed below.

The zero-temperature limit of the free energy also gives the residual
entropy on the interfaces of the ground-state phase diagram. The exact
values per elementary Cairo plaquette are listed in
Table~\ref{tab:residual-entropy}; their derivation and the definitions
of the constants appearing in the table are given in
Appendix~\ref{app:residual-entropy}.

\begin{table*}[t]
\caption{\label{tab:residual-entropy}
Exact residual entropy per elementary Cairo plaquette along the
zero-temperature interfaces and at the junction points shown in
Fig.~\ref{fig:Ph-dgm}. The constants \(G\), \(\operatorname{Cl}_2\),
and \(\mathcal{S}_{\star}\) are defined in
Appendix~\ref{app:residual-entropy}.}

\begin{ruledtabular}
\begin{tabular}{lccc}
Interface or point
&
Condition
&
Exact \(\mathcal{S}_0/k_{\mathrm B}\)
&
Numerical value
\\
\hline
Upper vertical interface
&
\(J_2=0,\quad J_0>0\)
&
\(0\)
&
\(0\)
\\[1mm]
Inclined interfaces
&
\(J_0=-|J_2|,\quad 0<|J_2|<|J_1|\)
&
\(\displaystyle
\frac{\operatorname{Cl}_2(\pi/3)}{\pi}\)
&
\(0.3230659472\ldots\)
\\[3mm]
Horizontal interfaces
&
\(J_0=-|J_1|,\quad |J_2|>|J_1|\)
&
\(\displaystyle
\frac{\operatorname{Cl}_2(\pi/3)}{\pi}\)
&
\(0.3230659472\ldots\)
\\[3mm]
Lower vertical interfaces
&
\(|J_2|=|J_1|,\quad J_0<-|J_1|\)
&
\(\displaystyle
\frac{2G}{\pi}\)
&
\(0.5831218081\ldots\)
\\[3mm]
Upper central point
&
\(J_0=0,\quad J_2=0\)
&
\(\ln 2\)
&
\(0.6931471806\ldots\)
\\[1mm]
Lateral junction points
&
\(J_0=-|J_1|,\quad |J_2|=|J_1|\)
&
\(\mathcal{S}_{\star}\)
&
\(0.6953733920\ldots\)
\\[1mm]
 AF$_2$ / AF$_3$ interiors &  $J_0<-\min(|J_1|,|J_2|),\quad |J_1|\neq|J_2|$ &  $0$ (subextensive) &  $0$
\end{tabular}
\end{ruledtabular}
\end{table*}

 \subsection{Magnetic order and ground-state degeneracy}
\label{sec:order}

The sectors are distinguished by the corner-spin structure factor
\begin{equation}
S_s(\mathbf{q})=\frac{1}{N_p}\sum_{m,n}\sum_{m',n'}
e^{i\mathbf{q}\cdot(\mathbf{r}_{mn}-\mathbf{r}_{m'n'})}
\langle s_{mn}s_{m'n'}\rangle ,
\label{eq:Sq}
\end{equation}
with $\mathbf{r}_{mn}=(m,n)$. A Bragg peak
$S_s(\mathbf{q}_\star)\propto N_p$ appears at the ordering wavevector
$\mathbf{q}_\star=(0,0)$ for FM and FIM and at
$\mathbf{q}_\star=(\pi,\pi)$ for
AF$_1$, with order parameter~\eqref{eq:AF1-checkerboard-order}. Since
plaquettes with $m+n$ even and odd have different orientations, $(\pi,\pi)$ is
a reciprocal-lattice vector of the Cairo lattice: FM, FIM, and AF$_1$ preserve
the lattice translations and break only the global spin inversion $Z_2$.

AF$_2$ and AF$_3$ are of a different nature. Their ground states
(Appendix~\ref{app:global-ground-states}) obey $s_{m+1,n+1}=-s_{m,n}$ (AF$_2$)
or $s_{m+1,n}=-s_{m,n+1}$ (AF$_3$), i.e., $s_{m,n}=(-1)^n \eta^{(2)}_{m-n}$ or
$s_{m,n}=(-1)^m \eta^{(3)}_{m+n}$, where $\eta^{(2)}_j,\eta^{(3)}_j=\pm1$ are independent line variables: each
fixes the spin sign along a diagonal or antidiagonal line, respectively, up to the staggering factor. On an even $L_x\times L_y$ torus there are
\begin{equation}
g_0=2^{\gcd(L_x,L_y)}
\label{eq:ground-state-degeneracy}
\end{equation}
ground states, as confirmed by exact enumeration up to $6\times6$ and
$4\times8$, so the residual entropy per plaquette vanishes. An individual
ground state can be fully ordered; e.g., $\eta^{(2)}_{m-n}\equiv1$ gives
$s_{m,n}=(-1)^n$, with a Bragg peak at $(0,\pi)$. In the equal-weight
average over the $g_0$ ground states, however, correlations are
perfect along a single diagonal direction and absent between lines, so the
averaged $S_s(\mathbf{q})$ has no Bragg peak but is enhanced along
$q_x+q_y=\pi$ (AF$_2$) or $q_x-q_y=\pi$ (AF$_3$), with maximum $\propto L$.
These sectors are characterized by the diagonal correlators
\begin{equation}
\mu_2=\langle s_{m,n}s_{m+1,n+1}\rangle,\qquad
\mu_3=\langle s_{m+1,n}s_{m,n+1}\rangle,
\label{eq:diagonal-correlators}
\end{equation}
with $\mu_2=-1$ in AF$_2$ and $\mu_3=-1$ in AF$_3$ at $T=0$. As shown below in Sec.~\ref{sec:critical-surface}, the
finite-temperature critical manifold does not enter the AF$_2$
and AF$_3$ regions. These sectors therefore remain disordered
at every $T>0$, despite their perfect diagonal correlations
at $T=0$.

\section{Mapping to the free-fermion eight-vertex model}
\label{sec:mapping}

Using the direct decoration transformation introduced in Ref. \citep{ono},
the bond-distorted Cairo pentagonal Ising model can be represented at
the level of local Boltzmann weights by a Union-Jack plaquette. The
same positive weights are directly the weights of the free-fermion
eight-vertex representation discussed by Choy and Baxter \citep{ch},
which allows one to determine the thermodynamic properties of the
pentagonal Ising model exactly.

\begin{figure}[t]
\includegraphics[scale=0.6]{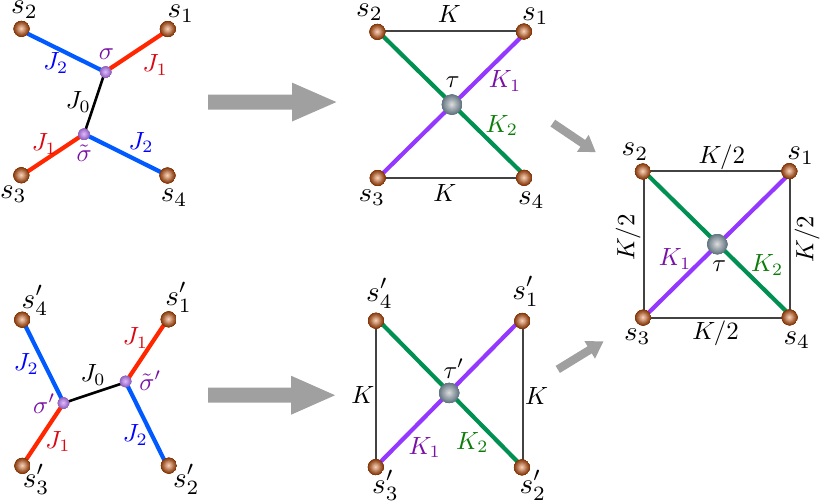}\caption{\label{fig:transf-pent}Mapping of an elementary plaquette of the
bond-distorted Cairo pentagonal lattice onto a Union-Jack representation
through the decoration transformation. The right panel shows the symmetrized
Union-Jack representation, where the bond $K$ is distributed as $K/2$
along the edges. The lower panels correspond to equivalent mappings
obtained by reflection with respect to a diagonal axis.}
\end{figure}

To perform this mapping, we consider an elementary square plaquette
of the lattice illustrated in Fig. \ref{fig:transf-pent}.
This plaquette serves as the fundamental cluster for the transformation
and should not be confused with the crystallographic unit cell. The
plaquette contains four corner spins $s_{1},s_{2},s_{3},s_{4}=\pm1$,
two three-coordinated spins $\sigma,\tilde{\sigma}=\pm1$, and an auxiliary
spin $\tau=\pm1$ that will appear after the decoration transformation.

The Hamiltonian of the elementary plaquette shown in the upper part
of Fig. \ref{fig:transf-pent} was introduced in Eq. \eqref{eq:pa}.
In dimensionless form it becomes
\begin{equation}
-\beta H_{p}=J'_{0}\sigma\tilde{\sigma}+J'_{1}(\sigma s_{1}+\tilde{\sigma}s_{3})+J'_{2}(\sigma s_{2}+\tilde{\sigma}s_{4}),
\end{equation}
where \(J_k'=\beta J_k\), \(k=0,1,2\), with
\(\beta=1/(k_BT)\), \(k_B\) the Boltzmann constant, and \(T\) the
absolute temperature.

The Boltzmann weight associated with this plaquette is obtained by
summing over the three-coordinated spins $\sigma$ and $\tilde{\sigma}$.
The resulting weight depends only on the four corner spins and can be
written as
\begin{equation}
{\displaystyle w(\{s\})=\sum_{\sigma,\tilde{\sigma}=\pm1}\mathrm{e}^{J'_{0}\sigma\tilde{\sigma}+[\sigma(J_{1}'s_{1}+J_{2}'s_{2})+\tilde{\sigma}(J_{1}'s_{3}+J_{2}'s_{4})]}}.\label{eq:w1}
\end{equation}

Because the plaquette is invariant under a simultaneous reversal of
all spins, the sixteen corner-spin configurations reduce to the
standard eight-vertex pairs. For the present bond-distorted plaquette
there are six independent weights, with $\xi_{6}=\xi_{5}$ and
$\xi_{8}=\xi_{7}$. Evaluating the Boltzmann weight $w(\{s\})$ gives

\begin{align}
\xi_{1}=w(+,+,+,+)= & 2\cosh\left[2(J_{1}'+J_{2}')\right]\mathrm{e}^{J'_{0}}+2\mathrm{e}^{-J'_{0}},
\label{eq:xi1_cairo}
\\
\xi_{2}=w(+,-,+,-)= & 2\cosh\left[2(J_{1}'-J_{2}')\right]\mathrm{e}^{J'_{0}}+2\mathrm{e}^{-J'_{0}},
\label{eq:xi2_cairo}
\\
\xi_{3}=w(+,+,-,-)= & 2\mathrm{e}^{J'_{0}}+2\cosh\left[2(J_{1}'+J_{2}')\right]\mathrm{e}^{-J'_{0}},
\label{eq:xi3_cairo}
\\
\xi_{4}=w(+,-,-,+)= & 2\mathrm{e}^{J'_{0}}+2\cosh\left[2(J_{1}'-J_{2}')\right]\mathrm{e}^{-J'_{0}},
\label{eq:xi4_cairo}
\\
\xi_{5}=w(+,-,+,+)= & 2\cosh\left(2J_{1}'\right)\mathrm{e}^{J'_{0}}+2\cosh\left(2J_{2}'\right)\mathrm{e}^{-J'_{0}},
\label{eq:xi5_cairo}
\\
\xi_{7}=w(+,+,-,+)= & 2\cosh\left(2J_{2}'\right)\mathrm{e}^{J'_{0}}+2\cosh\left(2J_{1}'\right)\mathrm{e}^{-J'_{0}}.
\label{eq:xi7_cairo}
\end{align}
In the corresponding Union-Jack representation \citep{va}, the effective
Hamiltonian of the transformed plaquette, shown on the right-hand side
of Fig. \ref{fig:transf-pent}, takes the form
\begin{align}
-\beta\widetilde{H}_{e}= & K'_{0}
+\tau[K'_{1}(s_{1}+s_{3})+K'_{2}(s_{2}+s_{4})]\nonumber\\
 & +K'(s_{1}s_{2}+s_{3}s_{4}),
\label{H2_eff}
\end{align}
where $K'_{0}=\beta K_{0}$, $K'_{1}=\beta K_{1}$,
$K'_{2}=\beta K_{2}$, and $K'=\beta K$. The parameter $K_{0}$
represents a constant energy shift, while $K_{1}$ and $K_{2}$
describe the interactions between the auxiliary spin $\tau$
and the corner spins $s_{i}$. The coupling $K$ accounts for the
interactions between neighboring corner spins.

The corresponding Boltzmann weight of the transformed plaquette is
obtained by summing over the auxiliary spin $\tau$ and reads
\begin{align}
\widetilde{w}(\{s\})= & \sum_{\tau=\pm1}
\exp\{K'_{0}+K'_{1}\tau(s_{1}+s_{3})
\nonumber\\
& +K'_{2}\tau(s_{2}+s_{4})
+K'(s_{1}s_{2}+s_{3}s_{4})\}.
\label{eq:w2}
\end{align}

\begin{figure}[t]
\begin{centering}
\includegraphics{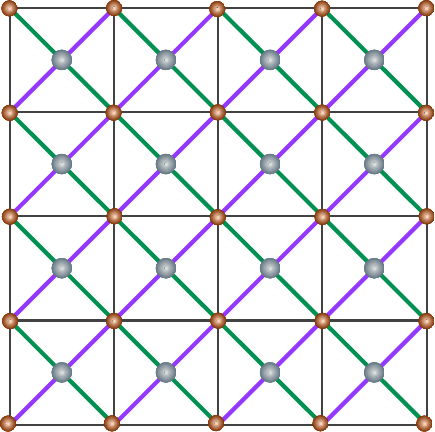}
\par\end{centering}
\caption{\label{fig:pent-latt-1}Bond-distorted Cairo pentagonal lattice after
the decoration transformation, showing the Union-Jack representation.
The effective model contains three types of interactions:
the edge coupling $K/2$ (black) between neighboring corner spins
and the center-corner couplings $K_{1}$ (purple) and $K_{2}$ (green).}
\end{figure}
The Boltzmann weights of the original plaquette and the transformed
plaquette must coincide for any configuration of the corner spins.
Therefore, we impose the condition $w(\{s\})=\widetilde{w}(\{s\})$,
where $w(\{s\})$ and $\widetilde{w}(\{s\})$ are given in Eqs. \eqref{eq:w1}
and \eqref{eq:w2}, respectively. Evaluating the transformed weight
for the six independent vertex weights yields
\begin{align}
\xi_{1}=\widetilde{w}(+,+,+,+)= & 2\mathrm{e}^{K'_{0}+2K'}\cosh\left[2(K'_{2}+K'_{1})\right],\label{eq:rot-w1}\\
\xi_{2}=\widetilde{w}(+,-,+,-)= & 2\mathrm{e}^{K'_{0}-2K'}\cosh\left[2(K'_{2}-K'_{1})\right],\\
\xi_{3}=\widetilde{w}(+,+,-,-)= & 2\mathrm{e}^{K'_{0}+2K'},\\
\xi_{4}=\widetilde{w}(+,-,-,+)= & 2\mathrm{e}^{K'_{0}-2K'},\\
\xi_{5}=\widetilde{w}(+,-,+,+)= & 2\mathrm{e}^{K'_{0}}\cosh(2K'_{1})=\xi_{6},\label{eq:rot-w5}\\
\xi_{7}=\widetilde{w}(+,+,-,+)= & 2\mathrm{e}^{K'_{0}}\cosh(2K'_{2})=\xi_{8}.
\end{align}
The effective couplings may be parametrized as
\begin{align}
\mathrm{e}^{K'_{0}}= & \frac{1}{2}\sqrt{\xi_{3}\xi_{4}},\qquad
K'=\frac{1}{4}\ln\left(\frac{\xi_{3}}{\xi_{4}}\right),\\
\cosh(2K'_{1})= & \frac{\xi_{5}}{\sqrt{\xi_{3}\xi_{4}}},\qquad
\cosh(2K'_{2})=\frac{\xi_{7}}{\sqrt{\xi_{3}\xi_{4}}}.
\label{eq:effective-couplings}
\end{align}
This parametrization in terms of \(K_1\) and \(K_2\) is a representation
at the level of local Boltzmann weights. In frustrated regions one may
have
\begin{equation}
\frac{\xi_5}{\sqrt{\xi_3\xi_4}}<1
\quad\hbox{or}\quad
\frac{\xi_7}{\sqrt{\xi_3\xi_4}}<1,
\end{equation}
so that one or both effective Union-Jack couplings may become complex.
This does not affect the exact thermodynamics: the original Cairo
weights and the symmetrized free-fermion weights used below remain real
and positive.
These expressions satisfy the free-fermion condition derived by
Fan and Wu \citep{Fan-wu}. In terms of the weights $\xi_{i}$,
the condition takes the form
\begin{equation}
\xi^{2}_{5}+\xi^{2}_{7}=\xi_{1}\xi_{2}+\xi_{3}\xi_{4}.\label{Exact-cond}
\end{equation}
Consequently, the mapped model belongs to the free-fermion eight-vertex
class.

The weight given in Eq. \eqref{eq:w2} can be further symmetrized
by distributing the bond couplings among neighboring plaquettes. Since
each edge of the Union-Jack lattice is shared by two adjacent plaquettes,
the interaction $K$ must be divided equally between them. This procedure
leads to the symmetrized weight
\begin{alignat}{1}
\omega(\{s\})= & 2\mathrm{e}^{K'_{0}+\frac{1}{2}K'(s_{1}s_{2}+s_{2}s_{3}+s_{3}s_{4}+s_{4}s_{1})}\nonumber \\
 & \times\cosh\left[K'_{1}(s_{1}+s_{3})+K'_{2}(s_{2}+s_{4})\right].
\label{eq:sym-weight}
\end{alignat}
This expression is obtained by reflecting the elementary plaquette
about a diagonal axis (see Fig. \ref{fig:transf-pent}) and redistributing
the $K$-bonds between neighboring plaquettes so that each perimeter
bond contributes equally to the two adjacent plaquettes. Because every
edge bond appears in exactly two neighboring plaquette weights, this
redistribution leaves their product, and hence the global partition
function, unchanged.

Evaluating the symmetrized weight for the independent spin configurations
yields

\begin{align}
\omega_{1}=\omega(+,+,+,+)= & 2\mathrm{e}^{K'_{0}+2K'}\cosh\left[2(K'_{2}+K'_{1})\right],\label{eq:rot-w1-1}\\
\omega_{2}=\omega(+,-,+,-)= & 2\mathrm{e}^{K'_{0}-2K'}\cosh\left[2(K'_{2}-K'_{1})\right],\\
\omega_{3}=\omega(+,+,-,-)= & 2\mathrm{e}^{K'_{0}},\\
\omega_{4}=\omega(+,-,-,+)= & 2\mathrm{e}^{K'_{0}},\\
\omega_{5}=\omega(+,-,+,+)= & 2\mathrm{e}^{K'_{0}}\cosh(2K'_{1})=\omega_{6},\label{eq:rot-w5-1}\\
\omega_{7}=\omega(+,+,-,+)= & 2\mathrm{e}^{K'_{0}}\cosh(2K'_{2})=\omega_{8}.\label{eq:rot-w6}
\end{align}

The symmetrized weights establish the exact local Union-Jack
representation with edge couplings $K/2$ and center-corner couplings
$K_{1}$ and $K_{2}$ \citep{va}. Following Choy and Baxter \citep{ch}, the weights in
Eqs.~\eqref{eq:rot-w1-1}-\eqref{eq:rot-w6} are simultaneously the
vertex weights $\omega_i$ of the associated free-fermion eight-vertex
model \citep{Fan-wu,baxter-free-ferm}. In terms of the plaquette weights $\xi_i$, the
one-to-one correspondence is

\begin{equation}
\omega_{3}=\omega_{4}=\sqrt{\xi_{3}\xi_{4}},\qquad\omega_{k}=\xi_{k},\ k=\{1,2,5,7\},\label{eq:ome}
\end{equation}
together with the symmetry relations
$\omega_{6}=\omega_{5}$ and $\omega_{8}=\omega_{7}$.

Thus each effective Cairo plaquette corresponds to one eight-vertex
vertex, with no additional normalization factor in extensive
quantities.

\section{Thermodynamics of the bond-distorted Cairo lattice}
\label{sec:thermodynamics}

The thermodynamic properties follow from the exact free-fermion
eight-vertex solution of Fan and Wu \citep{Fan-wu}.

The free energy per elementary Cairo plaquette, equivalently per
eight-vertex vertex because of the one-to-one correspondence just
established, is
\begin{equation}
\beta f=-\frac{1}{4\pi}\int^{2\pi}_{0}\ln\left[A(\phi)+\sqrt{Q(\phi)}\right]\mathrm{d}\phi,\label{eq:mr}
\end{equation}
where
\begin{equation}
Q(\phi)=A(\phi)^{2}-B(\phi)^{2}-C(\phi)^{2},\label{eq:Q-sqr}
\end{equation}
and the functions $A(\phi)$, $B(\phi)$, and $C(\phi)$ are given
by
\begin{alignat}{1}
A(\phi)= & \frac{1}{2}\left(\omega^{2}_{1}+\omega^{2}_{2}+2\omega^{2}_{3}\right)+\left(\omega_{1}-\omega_{2}\right)\omega_{3}\cos\phi,\\
B(\phi)= & \left(\omega_{1}-\omega_{2}\right)\omega_{3}+\left(\omega^{2}_{3}-\omega_{1}\omega_{2}\right)\cos\phi,\\
C(\phi)= & \left(\omega^{2}_{5}-\omega^{2}_{7}\right)\sin\phi.
\label{eq:ABC-omega}
\end{alignat}
Equivalently, expressing the result in terms of the plaquette weights
$\xi_{i}$, one obtains

\begin{alignat}{1}
A(\phi)= & \frac{1}{2}\left(\xi^{2}_{1}+\xi^{2}_{2}+2\xi_{3}\xi_{4}\right)+\left(\xi_{1}-\xi_{2}\right)\sqrt{\xi_{3}\xi_{4}}\cos\phi,\\
B(\phi)= & \left(\xi_{1}-\xi_{2}\right)\sqrt{\xi_{3}\xi_{4}}+\left(\xi_{3}\xi_{4}-\xi_{1}\xi_{2}\right)\cos\phi,\\
C(\phi)= & \left(\xi^{2}_{5}-\xi^{2}_{7}\right)\sin\phi.
\label{eq:ABC-xi}
\end{alignat}

In the equal-coupling case \(J_1=J_2\), the weights satisfy
\(\xi_4=\xi_2\) and \(\xi_7=\xi_5\), and the function \(C(\phi)\) vanishes identically.
In this case, the expression for $Q(\phi)$ given in
Ref.~\cite{moises} is incomplete: it coincides with Eq.~\eqref{eq:Q-sqr} at
$\phi=0,\pi$. Both expressions give the same critical condition. Away from these momenta,
the two expressions differ, which changes the free energy. The residual entropies in
Table~\ref{tab:residual-entropy}, obtained from the complete free energy
(Appendix~\ref{app:residual-entropy}), differ accordingly.

 \subsection{Gauge equivalence}
\label{sec:gauge}

Let $s_{m,n}$ be the upper-left corner spin of plaquette $(m,n)$. The
transformation
\begin{equation}
\begin{aligned}
s'_{m,n}&=(-1)^{m+n}s_{m,n},\\
\sigma'_{m,n}&=-(-1)^{m+n}\sigma_{m,n},\\
\tilde\sigma'_{m,n}&=-(-1)^{m+n}\tilde\sigma_{m,n},
\end{aligned}
\label{eq:gauge}
\end{equation}
leaves every $J_0$ and $J_1$ bond invariant and reverses every $J_2$ bond.
Together with the global reversal of the $\sigma$ spins, which maps
$(J_1,J_2)\to(-J_1,-J_2)$, it gives
\begin{equation}
f(T;J_0,J_1,J_2)=f(T;J_0,|J_1|,|J_2|),
\label{eq:feven}
\end{equation}
which also follows from Eqs.~\eqref{eq:ABC-xi}, since $J_2\to-J_2$ exchanges
$\xi_1\leftrightarrow\xi_2$ and $\xi_3\leftrightarrow\xi_4$ and amounts to
$\phi\to\phi+\pi$. Applied to the ferromagnetic configuration
\eqref{eq:app-FM-config}, Eq.~\eqref{eq:gauge} produces the AF$_1$
configuration \eqref{eq:app-AF1-config}. Hence AF$_1$ is
thermodynamically equivalent to the FM ($J_1>0$) or FIM ($J_1<0$) sector at
all temperatures, and its staggered corner-spin magnetization is the gauge
image of the corresponding uniform corner-spin magnetization.

\subsection{Thermodynamic functions}
\label{sec:thermodynamic-functions}

\subsubsection{Internal energy}
\label{sec:internal-energy}

The internal energy per plaquette is obtained from the temperature
derivative of the free energy,
$U=\frac{\partial(\beta f)}{\partial\beta}$.
Substituting the free-energy expression given in Eq. \eqref{eq:mr} yields
\begin{equation}
U=-\frac{1}{4\pi}\int^{2\pi}_{0}\frac{\partial}{\partial\beta}\ln\!\left[A(\phi)+\sqrt{Q(\phi)}\right]\,d\phi.
\label{eq:internal-energy-integral}
\end{equation}
The derivative of the logarithmic
term can be written as
\begin{equation}
\frac{\partial}{\partial\beta}\ln\!\left[A+\sqrt{Q}\right]=\frac{1}{A+\sqrt{Q}}\left(A_{\beta}+\frac{Q_{\beta}}{2\sqrt{Q}} \right),
\label{eq:log-derivative}
\end{equation}
with
\begin{equation}
Q_{\beta}=2AA_{\beta}-2BB_{\beta}-2CC_{\beta}.
\label{eq:Q-beta}
\end{equation}
\subsubsection{Entropy}
\label{sec:entropy}

We use the reduced entropy per plaquette,
\(\mathcal S/k_{\mathrm B}\). It follows from the standard
thermodynamic relation \(\mathcal S/k_{\mathrm B}=\beta(U-f)\). Using
Eqs. \eqref{eq:mr} and \eqref{eq:internal-energy-integral}, the reduced
entropy can therefore be written as
\begin{equation}
\mathcal S/k_{\mathrm B}=\!-\beta f-\frac{\beta}{4\pi}\int^{2\pi}_{0}\!\frac{1}{A+\sqrt{Q}}\left(A_{\beta}+\frac{Q_{\beta}}{2\sqrt{Q}}\right)\,d\phi.
\label{eq:entropy-integral}
\end{equation}
\subsubsection{Specific heat}
\label{sec:specific-heat}

We similarly use the reduced specific heat per plaquette,
\(\mathcal C/k_{\mathrm B}\). It is obtained from the
temperature derivative of the internal energy as
\(\mathcal C/k_{\mathrm B}=-\beta^{2}\frac{\partial U}{\partial\beta}\).

Substituting Eq. \eqref{eq:internal-energy-integral} and differentiating
with respect to $\beta$, the reduced specific heat becomes

\begin{equation}
\mathcal C/k_{\mathrm B}=\frac{\beta^{2}}{4\pi}\int^{2\pi}_{0}
\frac{\partial}{\partial\beta}\!\left[
\frac{2A_{\beta}\sqrt{Q}+Q_{\beta}}
{2\left(A+\sqrt{Q}\right)\sqrt{Q}}
\right]d\phi,
\label{eq:specific-heat-compact}
\end{equation}
where the subscript $\beta$ denotes differentiation with respect
to $\beta$.

Carrying out the derivative yields

\begin{alignat}{1}
\mathcal C/k_{\mathrm B}= & \frac{\beta^{2}}{4\pi}\int^{2\pi}_{0}\left[\frac{\left(4A_{\beta\beta}Q^{3/2}+2Q_{\beta\beta}Q-Q^{2}_{\beta}\right)}{4\left(A+\sqrt{Q}\right)Q^{3/2}}\right.\nonumber \\
 & \left.-\left(\frac{2A_{\beta}\sqrt{Q}+Q_{\beta}}{2(A+\sqrt{Q})\sqrt{Q}}\right)^{2}\right]d\phi,
\label{eq:specific-heat-expanded}
\end{alignat}

with
\begin{align}
Q_{\beta\beta}= & 2\left(A^{2}_{\beta}+AA_{\beta\beta}\right)
-2\left(B^{2}_{\beta}+BB_{\beta\beta}\right)\nonumber\\
& -2\left(C^{2}_{\beta}+CC_{\beta\beta}\right).
\label{eq:Q-betabeta}
\end{align}

The resulting one-dimensional integral can be evaluated numerically
for arbitrary coupling parameters. Its logarithmic critical divergence
is derived from the vanishing discriminant in
Sec.~\ref{sec:critical-behavior} \citep{Fan-wu,ch,Lin,Lin-Wu}.

\begin{figure}[t]
\centering
\includegraphics[width=0.43\textwidth]{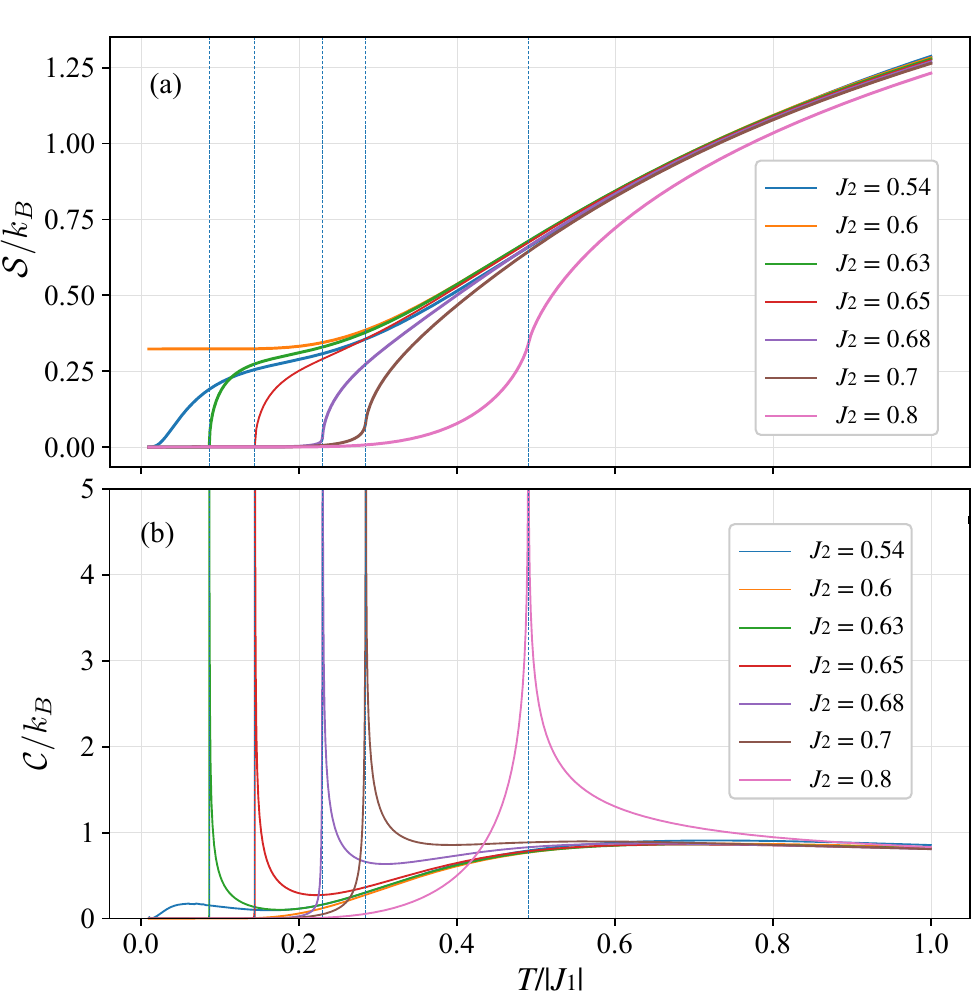}
\caption{\label{fig:SC-T}Reduced entropy \(\mathcal S/k_{\mathrm B}\)
(upper panel) and reduced specific heat \(\mathcal C/k_{\mathrm B}\)
(lower panel), both per elementary plaquette,
versus $T/|J_1|$, for $J_0/|J_1|=-0.6$, $J_1=-1$, and
	$J_2/|J_1|=0.54,0.60,0.63,0.65,0.68,0.70,$ and $0.80$. Dashed vertical
	lines mark the exact critical temperatures. The apparent peak heights
	are finite because the curves are displayed in a finite vertical window;
	at the dashed lines the reduced specific heat has the logarithmic
		divergence derived in Sec.~\ref{sec:critical-behavior}.}
\end{figure}
The reduced entropy and reduced specific heat are displayed in
Fig.~\ref{fig:SC-T} along constant-coupling cuts for $J_0/|J_1|=-0.6$ and $J_1=-1$. As
$J_2/|J_1|$ increases, the entropy varies more sharply with temperature
and the reduced specific heat develops a narrow peak. For
$J_2/|J_1|=0.63,0.65,0.68,0.70,$ and $0.80$, the peak positions coincide
with the exact critical temperatures marked by the dashed vertical
	lines and shift to higher temperatures as $J_2/|J_1|$ increases. The
	 cuts for $J_2/|J_1|=0.54$ and $0.60$ have no
critical root at any $T>0$, since $J_0\leqslant-\min(|J_1|,|J_2|)$ for these cuts
[Eq.~\eqref{eq:confine}], and show only a smooth noncritical background.

\subsection{Critical condition}
\label{sec:critical-condition}

For positive weights satisfying the free-fermion condition, Fan and Wu
\citep{Fan-wu} showed that criticality occurs when
\begin{equation}
\omega_{1}+\omega_{2}+\omega_{3}+\omega_{4}
=2\max\{\omega_{1},\omega_{2},\omega_{3},\omega_{4}\}.
\label{eq:fan-wu-criticality}
\end{equation}
In the present mapping, \(\omega_{3}=\omega_{4}=\sqrt{\xi_{3}\xi_{4}}>0\).
The maximum in Eq.~\eqref{eq:fan-wu-criticality} must therefore be
either \(\omega_{1}\) or \(\omega_{2}\). Indeed, if
\(\omega_{3}=\omega_{4}\) were the dominant weight, the Fan-Wu
condition would require \(\omega_{1}+\omega_{2}=0\), which is
impossible for positive weights. The criterion therefore
reduces to
\begin{equation}
\left[
\xi_{1}(\beta_{c})-\xi_{2}(\beta_{c})
\right]^{2}
=
4\xi_{3}(\beta_{c})\xi_{4}(\beta_{c}),
\label{eq:exact-critical-condition-xi}
\end{equation}
where $\beta_{c}=\frac{1}{k_{\mathrm B}T_{c}}$.
Thus Eq.~\eqref{eq:exact-critical-condition-xi} is the Fan-Wu
criticality criterion specialized to the bond-distorted Cairo
model, rather than a condition inferred only from a numerical anomaly.

In terms of the microscopic couplings, this condition reads
\begin{align}
&e^{4\beta_{c}J_{0}}
\sinh^{2}(2\beta_{c}J_{1})
\sinh^{2}(2\beta_{c}J_{2})
\nonumber\\
&\quad=
\left\{
e^{2\beta_{c}J_{0}}
+
\cosh\left[2\beta_{c}(J_{1}+J_{2})\right]
\right\}
\nonumber\\
&\qquad\times
\left\{
e^{2\beta_{c}J_{0}}
+
\cosh\left[2\beta_{c}(J_{1}-J_{2})\right]
\right\}.
\label{eq:critical-temperature-implicit}
\end{align}
For fixed \(J_{0}\), \(J_{1}\), and \(J_{2}\),
Eq.~\eqref{eq:critical-temperature-implicit} is generally a
transcendental equation for \(\beta_{c}\). Thus, although the
critical condition is exact, its positive roots must in general be
determined numerically.

The endpoint at which the critical mode becomes soft follows from the
same criterion. Here ``soft'' means that the discriminant vanishes,
$Q(\phi_c,T_c)=0$. At \(\phi=0\) and \(\phi=\pi\), the discriminant
factorizes as
\begin{equation}
Q(0)
=
\frac{1}{4}
(\xi_{1}+\xi_{2})^{2}
\left(
\xi_{1}-\xi_{2}
+
2\sqrt{\xi_{3}\xi_{4}}
\right)^{2},
\label{eq:Q-zero-factorized}
\end{equation}
and
\begin{equation}
Q(\pi)
=
\frac{1}{4}
(\xi_{1}+\xi_{2})^{2}
\left(
\xi_{1}-\xi_{2}
-
2\sqrt{\xi_{3}\xi_{4}}
\right)^{2}.
\label{eq:Q-pi-factorized}
\end{equation}
Equations~\eqref{eq:xi1_cairo} and \eqref{eq:xi2_cairo} give
\begin{equation*}
\xi_{1}-\xi_{2}
=4\mathrm{e}^{J'_{0}}\sinh(2J'_{1})\sinh(2J'_{2}),
\end{equation*}
and therefore
\begin{equation}
\operatorname{sgn}(\xi_{1}-\xi_{2})
=
\operatorname{sgn}(J_{1}J_{2}).
\label{eq:critical-mode-sign}
\end{equation}
Accordingly, the branch with \(\omega_{2}\) maximal becomes soft at
\begin{equation}
\phi_{c}=0,
\qquad
J_{1}J_{2}<0,
\label{eq:critical-mode-zero}
\end{equation}
whereas the branch with \(\omega_{1}\) maximal becomes soft at
\begin{equation}
\phi_{c}=\pi,
\qquad
J_{1}J_{2}>0.
\label{eq:critical-mode-pi}
\end{equation}
Thus \(J_1J_2<0\) selects the \(\omega_2\) critical branch, which is
connected to the checkerboard \({\rm AF}_1\) sector. Conversely,
\(J_1J_2>0\) selects the \(\omega_1\) branch, connected to the FM or
FIM sector depending on the individual signs of \(J_1\) and \(J_2\).
If either \(J_{1}=0\) or \(J_{2}=0\), then
\(\xi_{1}=\xi_{2}\), while \(\xi_{3}\xi_{4}>0\), and the Fan-Wu
criterion cannot be satisfied at finite temperature.

 The two branches are mapped onto each other by the gauge
transformation~\eqref{eq:gauge}.

 \subsection{Corner-spin order parameter}
\label{sec:order-parameter}
\begin{figure}[t]
\centering
\includegraphics[width=\columnwidth]{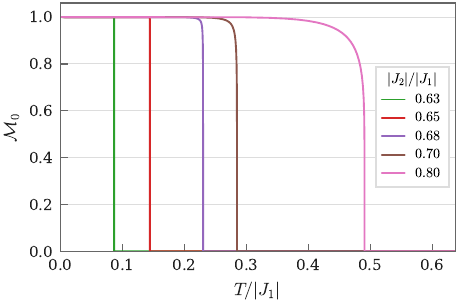}
\caption{\label{fig:M0}Corner-spin sublattice magnetization $\mathcal{M}_0$,
Eq.~\eqref{eq:M0}, for $J_0/|J_1|=-0.6$, $J_1=-1$, and the indicated
$|J_2|/|J_1|$: staggered AF$_1$ order parameter for $J_2>0$, uniform
corner-spin magnetization of the FIM phase for $J_2<0$. By the gauge
transformation~\eqref{eq:gauge} both cases are described by the same
curves.}
\end{figure}

The order parameter below $T_c$ is the corner-spin sublattice magnetization
$\mathcal{M}_0$, i.e., $|\langle s\rangle|$ in the FM and FIM phases and
$\bigl|\mathcal{M}_{\mathrm{AF}_1}^{(s)}\bigr|$ in AF$_1$; it differs from the total
magnetization $M=(M_0+2M_1)/3$. Since the corner spins are the face spins
of the free-fermion model, their spontaneous magnetization follows from
Baxter's result~\cite{baxter-free-ferm}, $\mathcal{M}_0^8=\Omega^2/(\Omega^2-1)$ for
$T<T_c$ and $\mathcal{M}_0=0$ above $T_c$. The auxiliary quantity
$\Omega^2$ is defined in terms of the weights~\eqref{eq:ome} by
\begin{equation}
\Omega^2=-\frac{(\xi_1+\xi_2)^2\left[(\xi_1-\xi_2)^2-4\xi_3\xi_4\right]}
{16\,\xi_5^2\,\xi_7^2},
\label{eq:Omega-xi}
\end{equation}
which vanishes on the critical manifold [Eq.~\eqref{eq:exact-critical-condition-xi}]
and is negative in the ordered regime. The free-fermion
condition~\eqref{Exact-cond} then gives
\begin{equation}
\mathcal{M}_0^{8}=\frac{\left(\xi_1^2+\xi_2^2-2\xi_3\xi_4\right)^2-4\left(\xi_5^2+\xi_7^2\right)^2}
{\left(\xi_1^2+\xi_2^2-2\xi_3\xi_4\right)^2-4\left(\xi_5^2-\xi_7^2\right)^2}.
\label{eq:M0}
\end{equation}
The distortion enters through $4(\xi_5^2-\xi_7^2)^2$, where
$\xi_5^2-\xi_7^2$ is the amplitude of $C(\phi)$ in Eq.~\eqref{eq:ABC-xi};
it vanishes for $J_1=J_2$.
The sublattice magnetization \eqref{eq:M0} is invariant under $J_2\to-J_2$
($\xi_1\leftrightarrow\xi_2$, $\xi_3\leftrightarrow\xi_4$), so by
Eq.~\eqref{eq:gauge} it holds in the FM, FIM, and AF$_1$ phases; it reduces
to Onsager's anisotropic result for $J_0\to+\infty$ and is shown in
Fig.~\ref{fig:M0}.

 \subsection{Parametrization of the critical surface}
\label{sec:critical-surface}
For prescribed temperature and couplings $J_1,J_2$, the critical value
of $J_0$ can be obtained explicitly. Defining
\begin{equation}
x=e^{2\beta J_{0}},
\qquad
c_{\pm}
=
\cosh\left[2\beta(J_{1}\pm J_{2})\right],
\label{eq:critical-surface-definitions}
\end{equation}
and
\begin{equation}
q
=
\sinh^{2}(2\beta J_{1})
\sinh^{2}(2\beta J_{2}),
\label{eq:critical-S-definition}
\end{equation}
the critical condition becomes the quadratic equation
\begin{equation}
(q-1)x^{2}
-
(c_{+}+c_{-})x
-
c_{+}c_{-}
=
0.
\label{eq:critical-quadratic-x}
\end{equation}
Since \(c_{+}c_{-}>0\), a finite positive solution for $x$ requires
\(q>1\). For \(q\leqslant1\), Eq.~\eqref{eq:critical-quadratic-x} has no
positive root, and the parametrized critical manifold has no point at
that prescribed temperature. The physical root is
\begin{equation}
x_{c}
=
\frac{
c_{+}+c_{-}
+
\sqrt{
(c_{+}-c_{-})^{2}
+
4q c_{+}c_{-}
}
}{
2(q-1)
}.
\label{eq:physical-critical-root}
\end{equation}
The critical manifold can therefore be parametrized as
\begin{equation}
J_{0,c}(T;J_{1},J_{2})
=
\frac{k_{\mathrm B}T}{2}
\ln x_{c}.
\label{eq:critical-surface-J0}
\end{equation}
This representation is particularly useful for constructing
finite-temperature phase diagrams, since it avoids solving
Eq.~\eqref{eq:critical-temperature-implicit} separately for each
value of \(J_{0}\).

 The parametrization also locates the critical manifold relative
to the ground-state phase diagram. Let $u=2\beta\max(|J_1|,|J_2|)$ and
$v=2\beta\min(|J_1|,|J_2|)$, so that $q=\sinh^2u\,\sinh^2v$ and
$c_+c_-=\cosh^2u+\sinh^2v$. On the boundary \eqref{eq:app-main-boundary},
$J_0=-\min(|J_1|,|J_2|)$, one has $x_0=e^{-v}$ and
$q\,x_0^2=\sinh^2u\,(\sinh v\,e^{-v})^2<\tfrac14\sinh^2u<c_+c_-$, so that the
left-hand side of Eq.~\eqref{eq:critical-quadratic-x} is negative at $x_0$.
Since it is also negative at $x=0$ and its leading coefficient $q-1$ is
positive whenever a root exists, it stays negative up to the positive root,
so $x_c>x_0$, i.e.,
\begin{equation}
J_{0,c}(T;J_1,J_2)>-\min(|J_1|,|J_2|)\qquad\text{for all } T>0 .
\label{eq:confine}
\end{equation}
The critical manifold is thus confined to the parallel-$\sigma$ region
(Appendix~\ref{app:parallel}) and never enters the AF$_2$ and AF$_3$ regions
(Appendix~\ref{app:antiparallel}). It terminates at $T=0$ on this boundary,
with $J_{0,c}\simeq-\min(|J_1|,|J_2|)+\gamma\,k_BT\ln2$, where $\gamma=1/2$ for
$|J_1|\neq|J_2|$ and $\gamma=3/4$ for $|J_1|=|J_2|$. Moreover, $q>1$ implies
$T_c<T_\ast$, with
\begin{equation}
\sinh\!\left(\frac{2|J_1|}{k_BT_\ast}\right)
\sinh\!\left(\frac{2|J_2|}{k_BT_\ast}\right)=1,
\label{eq:Tstar}
\end{equation}
the Onsager condition reached for $J_0\to+\infty$.

Finally, in the equal-coupling case \(J_{1}=J_{2}=J\),
Eq.~\eqref{eq:critical-temperature-implicit} reduces to
\begin{equation}
e^{4\beta_{c}J_{0}}
\sinh^{4}(2\beta_{c}J)
=
\left[
e^{2\beta_{c}J_{0}}
+
\cosh(4\beta_{c}J)
\right]
\left(
e^{2\beta_{c}J_{0}}+1
\right),
\label{eq:critical-equal-coupling}
\end{equation}
recovering the previously known critical condition for the Cairo
pentagonal Ising model \citep{uru,moises}.

 \subsection{Critical behavior}
\label{sec:critical-behavior}
Near a critical point the discriminant has the local form
\begin{equation}
Q(\phi,T)\simeq a\,(T-T_c)^2+b\,(\phi-\phi_c)^2 .
\label{eq:Qlocal}
\end{equation}
 Using the critical and free-fermion conditions one finds exactly
\begin{equation}
b=\frac12\left.\frac{\partial^2Q}{\partial\phi^2}\right|_{\phi_c,T_c}
=4\,\xi_5^2\,\xi_7^2>0 ,
\label{eq:bcoef}
\end{equation}
also for $J_1=J_2$, so the discriminant never degenerates in the momentum
direction. The thermal coefficient $a$ vanishes only where
$dJ_{0,c}/dT=0$. We call a critical point transversal if $a>0$, i.e., if
the temperature axis crosses the critical manifold transversally. We find
$dJ_{0,c}/dT>0$, hence $a>0$, near $T=0$ and numerically for all couplings
examined; a proof for arbitrary couplings is lacking.
At transversal critical points, $\Omega^2$ vanishes linearly in $T-T_c$.
Equation~\eqref{eq:M0} then gives $\mathcal{M}_0\propto(T_c-T)^{1/8}$,
characterizing a continuous order--disorder transition.
The leading singular kernel of the specific-heat integral at $T=T_c$ behaves as
$1/|\phi-\phi_c|$, and its $\phi$ integration yields
\begin{equation}
\mathcal{C}(T)\sim-\ln\left|\frac{T-T_c}{T_c}\right| ,
\end{equation}
the logarithmic singularity ($\alpha=0$) of the two-dimensional Ising class.
 At a nontransversal point ($a=0$), higher-order terms in
Eq.~\eqref{eq:Qlocal} would be required and this result would not follow.
Points of enhanced ground-state degeneracy and intersections of phase
boundaries lie at $T=0$, where the critical line ends
[Eq.~\eqref{eq:confine}]; near these endpoints a crossover to
zero-temperature behavior is expected. For $J_1J_2=0$ there is no
finite-temperature critical point.

\begin{figure}[!ht]
\centering
\includegraphics[width=\columnwidth]{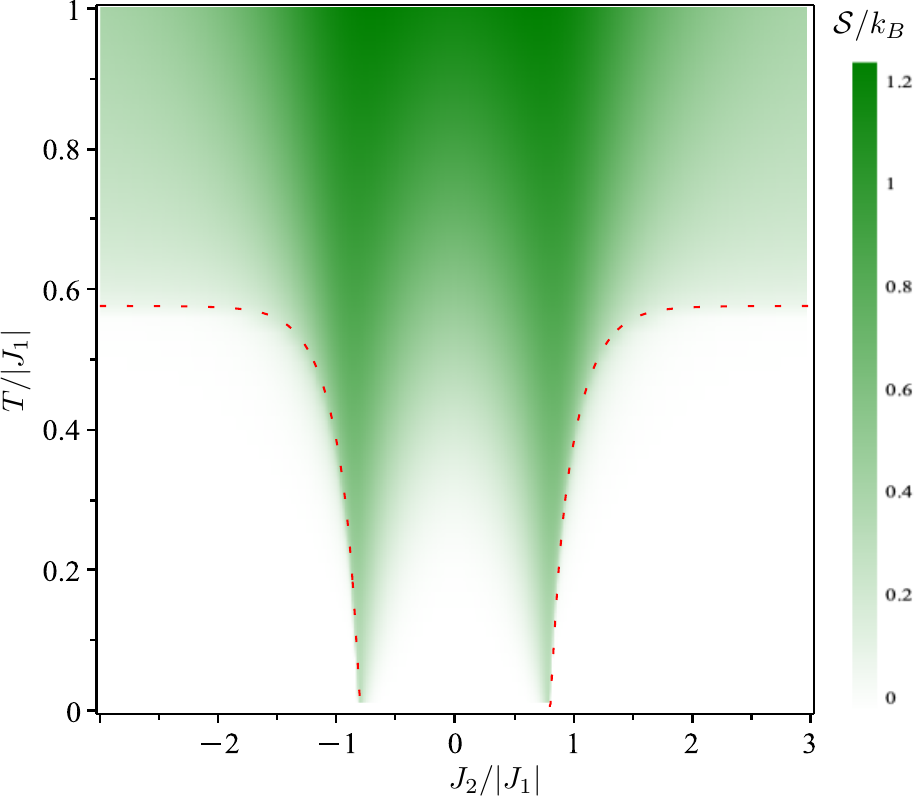}
\caption{\label{fig:crit-temp}Finite-temperature critical line in the
\((J_{2}/|J_{1}|,T/|J_{1}|)\) plane for $J_0/|J_1|=-0.8$ and
\(J_1=-1\). The green
background is the reduced entropy \(\mathcal S/k_{\mathrm B}\) per
elementary plaquette. The red dashed curve satisfies the exact Fan-Wu
condition, Eq.~\eqref{eq:critical-temperature-implicit}, and tracks the
upper edge of the enhanced-entropy region. Broader green patches away
from the dashed curve indicate finite-temperature competition between
nearby low-energy sectors, but not a separate critical manifold.}
\end{figure}
The narrow
enhanced-entropy region resembles thermodynamic profiles observed near
one-dimensional pseudo-transitions
\citep{pseudo-souza-rojas,pseudo-rojas-strecka,spc-crit,rojase}. Here, however, the
associated anomalies lie on the exact Fan-Wu critical manifold and are
genuine logarithmic singularities, since all critical points
examined are transversal.
For the region displayed in Fig.~\ref{fig:crit-temp}, the side with
\(J_2<0\) corresponds to the FIM-DP transition, whereas the side with
\(J_2>0\) corresponds to the \({\rm AF}_1\)-DP transition, DP denoting
the disordered phase. By Eq.~\eqref{eq:feven} the two sides are exactly
gauge equivalent, which explains the
symmetry of the line in Fig.~\ref{fig:crit-temp}; nevertheless, the
soft mode switches between $\phi_c=0$ and $\phi_c=\pi$ when the sign of
$J_1J_2$ changes [Eqs.~\eqref{eq:critical-mode-zero} and
\eqref{eq:critical-mode-pi}].

\section{Conclusions}
\label{sec:conclusions}

We have solved the bond-distorted Cairo pentagonal Ising model with two
inequivalent \(\sigma-s\) couplings, \(J_1\) and \(J_2\), together with
the \(\sigma-\sigma\) coupling \(J_0\), by mapping each elementary plaquette
at the level of local Boltzmann weights onto a Union-Jack representation
and directly onto a positive free-fermion eight-vertex model.

We obtained the ground-state phase diagram by
comparing the compatible plaquette energies. Besides the ferromagnetic
and uniform ferrimagnetic phases, the model supports three compensated
antiferromagnetic sectors. The AF$_1$ phase is gauge equivalent to the FM and
FIM phases, whereas AF$_2$ and AF$_3$ have only a subextensive degeneracy,
$2^{\gcd(L_x,L_y)}$, with correlations along a single diagonal direction; the
bond distortion thus lifts the macroscopic residual entropy $2G/\pi$ of the
equal-coupling frustrated sector.

For fixed \(T\), the critical surface is parametrized explicitly by
Eq.~\eqref{eq:critical-surface-J0}. It is confined to the
parallel-$\sigma$ region, so that AF$_2$ and AF$_3$ have no finite-temperature
ordered phase. The order parameter of the FM, FIM, and AF$_1$ phases, the
corner-spin sublattice magnetization, is given in closed form by
Eq.~\eqref{eq:M0}. In the
equal-coupling case \(J_1=J_2\), the critical condition reduces to the known
Cairo-lattice result of Refs.~\cite{uru,moises}, whereas the
thermodynamic expression of Ref.~\cite{moises} is incomplete away from
criticality.

As shown in Figs.~\ref{fig:SC-T} and \ref{fig:crit-temp}, the narrow
thermodynamic anomalies track the exact critical line, where, at
transversal critical points, the specific heat displays the logarithmic
singularity of the two-dimensional Ising class.

Constructing the associated XY-type quantum
chain~\cite{Suzuki1971,Krinsky1972} is a possible extension of the present
free-fermion solution.

As a
two-dimensional Ising model, the present system is a minimal
bond-distorted analogue rather than a quantitative model of
$\mathrm{Bi}_{2}\mathrm{Fe}_{4}\mathrm{O}_{9}$, where additional
anisotropies and interlayer couplings are relevant. It nevertheless
provides a controlled benchmark for numerical and approximate studies
of pentagonal-lattice systems with inequivalent exchange paths.

\section{Acknowledgments}

The author thanks CNPq and FAPEMIG for partial financial support.
\appendix

\section{Global ground-state configurations and bulk magnetization}
\label{app:global-ground-states}

The states displayed in Sec.~\ref{sec:ground-states} are representative configurations of
a single elementary plaquette. In the full Cairo lattice, however,
neighboring plaquettes are rotated by \(90^\circ\) and share their
four-coordinated corner spins. A locally optimal isolated plaquette
therefore does not, by itself, determine a globally compatible
zero-temperature state. This point is especially important for the
antiparallel-\(\sigma\) sectors, where the two plaquette orientations
may carry different local energies before the bulk average is taken.

\subsection{Exact ground-state energy}

Let \(N_p\) denote the number of elementary Cairo plaquettes.
According to the mapping derived in Sec.~\ref{sec:mapping}, the partition function
is that of a free-fermion eight-vertex model with weights
\(\omega_i\). The symmetry of these weights and the free-fermion
condition are given in Eqs.~\eqref{eq:ome} and \eqref{Exact-cond}.

Define
\begin{equation}
\omega_{\rm max}
=
\max\{\omega_1,\omega_2,\omega_3\}.
\label{eq:app-Omega}
\end{equation}
The free-fermion condition implies
\begin{equation}
\omega_5^2\leqslant 2\omega_{\rm max}^2,
\qquad
\omega_7^2\leqslant 2\omega_{\rm max}^2.
\label{eq:app-weight-bound}
\end{equation}
Thus every vertex weight is bounded from above by
\(\sqrt{2}\omega_{\rm max}\).

The uniform vertex-1 and vertex-2 configurations are admissible.
When \(\omega_3=\omega_4\) is dominant, an alternating
vertex-3-vertex-4 configuration is admissible on an even periodic
lattice. Hence at least one allowed vertex configuration has weight
\(\omega_{\rm max}^{N_p}\). Since the total number of vertex
configurations is smaller than \(8^{N_p}\), the partition function
satisfies
\begin{equation}
\omega_{\rm max}^{N_p}
\leqslant
Z
\leqslant
\left(8\sqrt{2}\,\omega_{\rm max}\right)^{N_p}.
\label{eq:app-Z-bounds}
\end{equation}
The factor \(8\sqrt{2}\) is independent of temperature and therefore
does not contribute to the zero-temperature energy. It follows that
the exact ground-state energy per elementary plaquette is
\begin{equation}
e_0
=
-\lim_{\beta\rightarrow\infty}
\frac{1}{\beta}\ln\omega_{\rm max}.
\label{eq:app-e0-weights}
\end{equation}

Using the microscopic weights in
Eqs.~\eqref{eq:xi1_cairo}-\eqref{eq:xi7_cairo}, together with
\(\omega_3=\sqrt{\xi_3\xi_4}\), one obtains
\begin{align}
\lim_{\beta\rightarrow\infty}
\frac{1}{\beta}\ln\omega_1
&=
\max\left\{
J_0+2|J_1+J_2|,
-J_0
\right\},
\label{eq:app-exp-w1}
\\
\lim_{\beta\rightarrow\infty}
\frac{1}{\beta}\ln\omega_2
&=
\max\left\{
J_0+2|J_1-J_2|,
-J_0
\right\},
\label{eq:app-exp-w2}
\\
\lim_{\beta\rightarrow\infty}
\frac{1}{\beta}\ln\omega_3
&=
\frac{1}{2}
\max\left\{
-J_0+2|J_1+J_2|,J_0
\right\}
\nonumber\\
&\quad+
\frac{1}{2}
\max\left\{
-J_0+2|J_1-J_2|,J_0
\right\}.
\label{eq:app-exp-w3}
\end{align}

Using
\begin{equation}
\max\{|J_1+J_2|,|J_1-J_2|\}
=
|J_1|+|J_2|,
\label{eq:app-identity}
\end{equation}
Eqs.~\eqref{eq:app-e0-weights}-\eqref{eq:app-exp-w3}
reduce to
\begin{equation}
e_0
=
\min
\left\{
-J_0-2|J_1|-2|J_2|,
\;
J_0-2\max(|J_1|,|J_2|)
\right\}.
\label{eq:app-exact-e0}
\end{equation}

Equation~\eqref{eq:app-exact-e0} gives the complete ground-state
energy of the model. Since it follows from the exact partition function
before any restriction to a periodic ansatz, it excludes both periodic
and aperiodic configurations with energy lower than the branches listed
in Sec.~\ref{sec:ground-states}. Equivalently, Eq.~\eqref{eq:app-exact-e0} is the minimum
of the energy set \(\mathcal E\) introduced in Eq.~\eqref{eq:energy-set}.
The subsections below construct explicit globally compatible
representatives of the FM, FIM, \({\rm AF}_1\), \({\rm AF}_2\), and
\({\rm AF}_3\) sectors, thereby showing that the branches selected by
the exact energy are actually attained.

The boundary between the two energy branches in
Eq.~\eqref{eq:app-exact-e0} is
\begin{equation}
J_0=-\min(|J_1|,|J_2|).
\label{eq:app-main-boundary}
\end{equation}

To write the compatible configurations explicitly, we label the
plaquette position in the underlying square array by \((m,n)\). The
 upper-left corner spin of this plaquette is denoted by \(s_{mn}\).
The two three-coordinated spins inside the plaquette are denoted by
\(\sigma_{mn}\) and \(\tilde{\sigma}_{mn}\). Plaquettes with \(m+n\)
even have the orientation used in Eq.~\eqref{eq:plaquette-state-notation},
whereas those with \(m+n\) odd are rotated by \(90^\circ\).
 In both orientations, the $J_1$ bonds connect the
three-coordinated spins to the upper-right and lower-left corners, and
$J_2$ to the upper-left and lower-right corners. The rotation changes the
orientation of the $J_0$ bond and the pairing of corners with the internal
spins, but does not interchange the two bond families.
In the thermodynamic bulk limit, the compensated \({\rm AF}_1\),
\({\rm AF}_2\), and \({\rm AF}_3\) ground-state sectors have
\(M_0=M_1=M=0\). Even periodic lattices provide convenient
commensurate realizations of these patterns. With open or incompatible
boundaries, possible imbalances are boundary effects and are
subextensive, \(M=O(L^{-1})\to0\).

\subsection{\texorpdfstring{Parallel-\(\sigma\) sectors}{Parallel sigma sectors}}
\label{app:parallel}

For $J_0>-\min(|J_1|,|J_2|)$, the first branch of Eq.~\eqref{eq:app-exact-e0} is selected and the
two three-coordinated spins are parallel in the corresponding phases.

For \(J_1>0\) and \(J_2>0\), the ferromagnetic sector is realized by
\begin{equation}
s_{mn}=\sigma_{mn}=\tilde{\sigma}_{mn}=\eta,
\qquad
\eta=\pm1.
\label{eq:app-FM-config}
\end{equation}
Thus \(M_0=M_1=\eta\) and \(M_{\rm FM}=\eta\), as stated in Sec.~\ref{sec:ground-states}.

For \(J_1<0\) and \(J_2<0\), the ferrimagnetic sector is realized by
\begin{equation}
s_{mn}=\eta,
\qquad
\sigma_{mn}=\tilde{\sigma}_{mn}=-\eta,
\qquad
\eta=\pm1.
\label{eq:app-FIM-config}
\end{equation}
Consequently, \(M_0=\eta\), \(M_1=-\eta\), and
\begin{equation}
\left|M_{\rm FIM}\right|
=
\left|\frac{M_0+2M_1}{3}\right|
=
\frac{1}{3}.
\label{eq:app-FIM-magnetization}
\end{equation}

When \(J_1J_2<0\), the two bond families favor opposite
orientations of the corner spins relative to the parallel
\(\sigma\) pair. A compatible configuration is
\begin{equation}
s_{mn}=(-1)^{m+n},
\qquad
\sigma_{mn}=\tilde{\sigma}_{mn}=\operatorname{sgn}(J_2)\,s_{mn},
\label{eq:app-AF1-config}
\end{equation}
which satisfies the global shared-spin constraints and
realizes the parallel-\(\sigma\) energy branch selected by
Eq.~\eqref{eq:app-exact-e0}. It also implies
\begin{equation}
\sum_i s_i=0,
\qquad
\sum_i\sigma_i=0
\label{eq:app-AF1-sums}
\end{equation}
for the commensurate periodic realization. Thus, in the thermodynamic
bulk limit, \(M_0=M_1=0\) and \(M_{{\rm AF}_1}=0\).

The two signs of \(J_1J_2<0\) select the barred or unbarred
\({\rm AF}_1\) energy branch listed in Sec.~\ref{sec:ground-states}.

The value \(2/3\) obtained from one representative plaquette is a
local plaquette moment. It alternates from one plaquette to the next
and does not represent the uniform bulk magnetization.

\subsection{\texorpdfstring{Antiparallel-\(\sigma\) sectors}{Antiparallel sigma sectors}}
\label{app:antiparallel}

For $J_0<-\min(|J_1|,|J_2|)$, the second branch of Eq.~\eqref{eq:app-exact-e0} is selected and the
two three-coordinated spins are antiparallel in every
plaquette,
\begin{equation}
\sigma_{mn}=-\tilde{\sigma}_{mn}.
\label{eq:app-antiparallel-sigma}
\end{equation}
Consequently, \(M_1=0\).

When \(|J_2|>|J_1|\), the \(J_2\) bonds select the
\({\rm AF}_2\) sector. The ground-state constraint on the corner
spins is
\begin{equation}
s_{m+1,n+1}=-s_{mn}.
\label{eq:app-AF2-constraint}
\end{equation}
A simple representative is
\begin{equation}
\begin{aligned}
s_{mn}&=(-1)^n,
&
\sigma_{mn}
&=
\operatorname{sgn}(J_2)(-1)^n,
\\
\tilde{\sigma}_{mn}&=-\sigma_{mn}.
\end{aligned}
\label{eq:app-AF2-representative}
\end{equation}

 On an even $L_x\times L_y$ torus the translation
$(m,n)\mapsto(m+1,n+1)$ has $\gcd(L_x,L_y)$ orbits, each contributing an
independent binary choice, which gives Eq.~\eqref{eq:ground-state-degeneracy}. Minimizing the
internal spins, the energy depends on the line variables $\eta^{(2)}_j$ only through
$\sum_{m,n}(-1)^{m+n}s_{m,n}(s_{m+1,n}-s_{m,n+1})$, which vanishes by the
constraint \eqref{eq:app-AF2-constraint}; all these states are therefore
degenerate. The AF$_3$ result follows by a $90^\circ$ rotation and
$J_1\leftrightarrow J_2$.

The orientation-resolved quantities introduced below refer to the local
energies of the two plaquette orientations within the globally
compatible \({\rm AF}_2\) pattern. They should not be confused with the
representative plaquette energies \(\varepsilon_2\) and
\(\bar{\varepsilon}_2\) introduced in Sec.~\ref{sec:ground-states}.
For the two plaquette orientations, the corresponding local energies
are denoted by
\begin{align}
\varepsilon_{{\rm AF}_2}^{(0)}
&=
J_0-2|J_2|
-
2J_1\operatorname{sgn}(J_2),
\nonumber\\
\varepsilon_{{\rm AF}_2}^{(\pi/2)}
&=
J_0-2|J_2|
+
2J_1\operatorname{sgn}(J_2).
\label{eq:app-AF2-local-energies}
\end{align}
The lattice contains equal numbers of plaquettes with orientations
\(0\) and \(\pi/2\). Therefore the terms that depend on the plaquette
orientation cancel only after this bulk average is taken:
\begin{equation}
E_{{\rm AF}_2,\mathrm{sel}}
=
\frac{
\varepsilon_{{\rm AF}_2}^{(0)}
+
\varepsilon_{{\rm AF}_2}^{(\pi/2)}
}{2}
=
J_0-2|J_2|.
\label{eq:app-AF2-selected}
\end{equation}
Summing Eq.~\eqref{eq:app-AF2-constraint} over the periodic lattice
gives
\begin{equation}
\sum_{m,n}s_{mn}
=
-\sum_{m,n}s_{mn},
\label{eq:app-AF2-sum}
\end{equation}
since on a periodic lattice the translated sum
\(\sum_{m,n}s_{m+1,n+1}\) equals \(\sum_{m,n}s_{mn}\).
Hence \(M_0=0\) in the commensurate periodic realization, and together
with \(M_1=0\) this gives \(M_{{\rm AF}_2}=0\) in the thermodynamic
bulk limit.

When \(|J_1|>|J_2|\), the \(J_1\) bonds select the
\({\rm AF}_3\) sector. The corner-spin constraint is
\begin{equation}
s_{m+1,n}=-s_{m,n+1}.
\label{eq:app-AF3-constraint}
\end{equation}
A representative configuration is
\begin{equation}
\begin{aligned}
s_{mn}&=(-1)^n,
&
\sigma_{mn}
&=
\operatorname{sgn}(J_1)(-1)^m,
\\
\tilde{\sigma}_{mn}&=-\sigma_{mn}.
\end{aligned}
\label{eq:app-AF3-representative}
\end{equation}

Analogously, the following orientation-resolved quantities are local
energies inside the globally compatible \({\rm AF}_3\) pattern, not the
representative plaquette energies \(\varepsilon_3\) and
\(\bar{\varepsilon}_3\) of Sec.~\ref{sec:ground-states}.
For the two plaquette orientations, we write
\begin{align}
\varepsilon_{{\rm AF}_3}^{(0)}
&=
J_0-2|J_1|
-
2J_2\operatorname{sgn}(J_1),
\nonumber\\
\varepsilon_{{\rm AF}_3}^{(\pi/2)}
&=
J_0-2|J_1|
+
2J_2\operatorname{sgn}(J_1).
\label{eq:app-AF3-local-energies}
\end{align}
Again, the two orientations occur in equal numbers. The
orientation-dependent terms cancel only after averaging over the two
orientation classes, giving
\begin{equation}
E_{{\rm AF}_3,\mathrm{sel}}
=
\frac{
\varepsilon_{{\rm AF}_3}^{(0)}
+
\varepsilon_{{\rm AF}_3}^{(\pi/2)}
}{2}
=
J_0-2|J_1|.
\label{eq:app-AF3-selected}
\end{equation}
Summing Eq.~\eqref{eq:app-AF3-constraint} over the periodic lattice
gives
\begin{equation}
\sum_{m,n}s_{mn}=0.
\label{eq:app-AF3-sum}
\end{equation}
Together with \(M_1=0\), this yields \(M_0=0\) and
\(M_{{\rm AF}_3}=0\) in the thermodynamic bulk limit.

The ground-state sectors \({\rm AF}_2\) and \({\rm AF}_3\) are related by a
\(90^\circ\) rotation combined with the exchange of the two
inequivalent bond families.

\subsection{Magnetic classification and finite-size verification}

\begin{table}[t]
\caption{\label{tab:app-finite-size}
Independent finite-size verification of the ground-state energy and
uniform magnetization. The same results were obtained for all sizes
listed in Eq.~\eqref{eq:app-sizes}.}
\begin{ruledtabular}
\begin{tabular}{cccc}
 Sector & \((J_0,J_1,J_2)\) & \(E_0/N_p\) & Ground-state \(M\)\\
\hline
\({\rm FM}\)   & \((0.5,1,0.6)\)    & \(-3.7\) & \(\pm1\)\\
\({\rm FIM}\)  & \((0.5,-1,-0.6)\)  & \(-3.7\) & \(\pm1/3\)\\
\({\rm AF}_1\) & \((0.5,1,-0.6)\)   & \(-3.7\) & \(0\)\\
\({\rm AF}_2\) & \((-1,0.4,-1)\)    & \(-3\)   & \(0\)\\
\({\rm AF}_3\) & \((-1,1,0.4)\)     & \(-3\)   & \(0\)
\end{tabular}
\end{ruledtabular}
\end{table}

The compatibility analysis was checked independently by exact
finite-size calculations. The complete Hamiltonian was enumerated
on a periodic \(2\times2\) plaquette lattice. A separate
zero-temperature min-plus transfer calculation was performed for
periodic lattices of sizes
\begin{equation}
2\times2,\qquad
4\times4,\qquad
6\times6,\qquad
4\times8.
\label{eq:app-sizes}
\end{equation}
 At representative interior points, these calculations
confirm the exact energy \eqref{eq:app-exact-e0}, the compatible
configurations and bulk magnetizations in Table~\ref{tab:app-finite-size},
and the degeneracy~\eqref{eq:ground-state-degeneracy}.

\section{Residual entropy from the zero-temperature free energy}
\label{app:residual-entropy}

The residual entropies listed in Table~\ref{tab:residual-entropy} are
obtained by taking the zero-temperature limit of the exact free energy,
Eq.~\eqref{eq:mr}. Along a ground-state interface or junction, the
dominant part of the Fan-Wu kernel has the form
\begin{equation}
A(\phi)+\sqrt{Q(\phi)}
\sim
e^{-2\beta E_0}
\Lambda_0(\phi),
\qquad
\beta\to\infty,
\label{eq:appB-lambda-def}
\end{equation}
where \(E_0\) is the selected ground-state energy per Cairo plaquette.
Substituting Eq.~\eqref{eq:appB-lambda-def} in Eq.~\eqref{eq:mr} gives
the residual entropy per plaquette as
\begin{equation}
\frac{{\mathcal S}_0}{k_{\mathrm B}}
=
\frac{1}{4\pi}
\int_0^{2\pi}\ln \Lambda_0(\phi)\,d\phi .
\label{eq:appB-residual-general}
\end{equation}
For later use we define Catalan's constant and the Clausen function as
\begin{equation}
G
=
\sum_{n=0}^{\infty}
\frac{(-1)^n}{(2n+1)^2},
\qquad
\operatorname{Cl}_2(\theta)
=
\sum_{n=1}^{\infty}
\frac{\sin(n\theta)}{n^2}.
\label{eq:appB-special-constants}
\end{equation}
The limiting functions \(\Lambda_0\) are obtained directly from the
dominant low-temperature terms of the weights
\(\omega_i\) in Eqs.~\eqref{eq:ome} and
\eqref{eq:xi1_cairo}-\eqref{eq:xi7_cairo}. The resulting elementary
integrals are as follows.

On the upper vertical interface, only one vertex sector remains
extensively dominant, so that \(\Lambda_0(\phi)=1\) and
\(\mathcal{S}_0=0\). On the inclined and horizontal interfaces,
the same reduced kernel is obtained after interchanging the two
distorted bond families. After the dominant Boltzmann power is factored
out, the remaining angular integral can be written as
\begin{equation}
\frac{1}{4\pi}
\int_0^{2\pi}\ln\Lambda_{\rm ih}(\phi)\,d\phi
=
-
\frac{1}{\pi}
\int_0^{\pi/3}
\ln\left[2\sin\left(\frac{t}{2}\right)\right]dt,
\label{eq:appB-ih-reduction}
\end{equation}
where the subscript ``ih'' denotes either the inclined or the horizontal
interface class. Hence Eq.~\eqref{eq:appB-residual-general} gives
\begin{equation}
\frac{{\mathcal S}_0}{k_{\mathrm B}}
=
-
\frac{1}{\pi}
\int_0^{\pi/3}
\ln\left[2\sin\left(\frac{t}{2}\right)\right]dt
=
\frac{\operatorname{Cl}_2(\pi/3)}{\pi},
\label{eq:appB-clausen}
\end{equation}
which gives the second and third entries of
Table~\ref{tab:residual-entropy}.

On the lower vertical interfaces, \(|J_2|=|J_1|\) with
\(J_0<-|J_1|\), the analogous reduced kernel satisfies
\begin{equation}
\frac{1}{4\pi}
\int_0^{2\pi}\ln\Lambda_{\rm lv}(\phi)\,d\phi
=
-
\frac{2}{\pi}
\int_0^{\pi/4}\ln(\tan t)\,dt,
\label{eq:appB-lv-reduction}
\end{equation}
where ``lv'' denotes the lower vertical interface class. Therefore
\begin{equation}
\frac{{\mathcal S}_0}{k_{\mathrm B}}
=
-
\frac{2}{\pi}
\int_0^{\pi/4}\ln(\tan t)\,dt
=
\frac{2G}{\pi}.
\label{eq:appB-catalan}
\end{equation}

 As a finite-size consistency check of Eq.~\eqref{eq:appB-catalan},
exact ground-state enumeration on
periodic lattices at $(J_0,J_1,J_2)=(-1,0.6,0.6)$ gives
$\ln g_0/N_p=0.7945$, $0.6371$, and $0.6073$ for $2\times2$, $4\times4$,
and $6\times6$ plaquettes. A finite-size extrapolation with a $1/L^2$
correction yields $0.5835$ from the two largest sizes, in agreement with
$2G/\pi=0.58312\ldots$.
At the upper central point \(J_0=J_2=0\), the dominant local degeneracy
is simply twofold per elementary plaquette, giving
\begin{equation}
\frac{{\mathcal S}_0}{k_{\mathrm B}}=\ln2.
\label{eq:appB-ln2}
\end{equation}
Finally, at the lateral junction points
\(J_0=-|J_1|\) and \(|J_2|=|J_1|\), the limiting kernel is
\begin{equation}
\Lambda_\star(\phi)
=
\frac{5}{2}
+
\sqrt{2}\cos\phi
+
\sqrt{
\tfrac{9}{2}
-
\left(\sqrt{2}\cos\phi-\tfrac12\right)^2},
\label{eq:appB-lambda-star}
\end{equation}
and Eq.~\eqref{eq:appB-residual-general} gives
\(\mathcal{S}_0/k_{\mathrm B}=\mathcal S_\star\), where
\begin{align}
\mathcal S_\star
={}&
\frac{1}{4\pi}
\int_0^{2\pi}\ln\Lambda_\star(\phi)\,d\phi
\nonumber\\
={}&
0.695373391982\ldots .
\label{eq:residual-junction}
\end{align}


\begin{thebibliography}{99}
\bibitem{cairo} E. Ressouche, V. Simonet, B. Canals, M. Gospodinov,
and V. Skumryev, Phys. Rev. Lett. \textbf{103}, 267204 (2009).

\bibitem{pchelkina} Z. V. Pchelkina and S. V. Streltsov, Phys. Rev. B
\textbf{88}, 054424 (2013).

\bibitem{rouso} I. Rousochatzakis, A. M. L\"auchli, and R. Moessner,
Phys. Rev. B \textbf{85}, 104415 (2012).

\bibitem{lenander} E. Y. Lenander, F. B. Nielsen, J. Lass, U. B.
Hansen, K. M. L. Krighaar, A. Preuss, T. Weber, M. Enderle, H.
Jacobsen, U. Stuhr, R. Kajimoto, M. Nakamura, M. Burianek, A. Kirsch,
H. M. R{\o}nnow, K. Lefmann, and P. P. Deen, Phys. Rev. B
\textbf{113}, 014424 (2026).

\bibitem{Iliev} M. N. Iliev, A. P. Litvinchuk, V. G. Hadjiev,
M. M. Gospodinov, V. Skumryev, and E. Ressouche, Phys. Rev. B
\textbf{81}, 024302 (2010).

\bibitem{Liu} T. Liu, Y. Xu, and C. Zeng, Mater. Sci. Eng. B
\textbf{176}, 535 (2011).

\bibitem{KJin} K. Jin, B. Luo, S. Zhao, J. Wang, and C. Chen, Chin.
Phys. Lett. \textbf{28}, 087301 (2011).

\bibitem{tsirlin} A. A. Tsirlin, I. Rousochatzakis, D. Filimonov,
D. Batuk, M. Frontzek, and A. M. Abakumov, Phys. Rev. B \textbf{96},
094420 (2017).

\bibitem{cairo-hubb} A. Ralko, Phys. Rev. B \textbf{84}, 184434
(2011).

\bibitem{Shengming} L. Sheming \textit{et al.}, Inorg. Chem.
\textbf{44}, 282 (2005).

\bibitem{on} L. Onsager, Phys. Rev. \textbf{65}, 117 (1944).

\bibitem{gr} H. S. Green and C. A. Hurst, \textit{Order-Disorder
Phenomena} (Interscience, New York, 1964).

\bibitem{ho} R. M. F. Houtappel, Physica \textbf{16}, 425 (1950);
K. Husimi and I. Syozi, Prog. Theor. Phys. \textbf{5}, 177 (1950).

\bibitem{sy} I. Syozi, Prog. Theor. Phys. \textbf{6}, 306 (1951).

\bibitem{uti} T. Utiyama, Prog. Theor. Phys. \textbf{6}, 907 (1951).

\bibitem{va} V. G. Vaks, A. I. Larkin, and N. Yu. Ovchinnikov, Zh.
Eksp. Teor. Fiz. \textbf{49}, 1180 (1965) [Sov. Phys. JETP
\textbf{22}, 820 (1966)].

\bibitem{sun} F. Sun, X. M. Kong, and X. Ch. Yin, Commun. Theor. Phys.
\textbf{45}, 555 (2006).

\bibitem{fisher} M. E. Fisher, Phys. Rev. \textbf{113}, 969 (1959).

\bibitem{wannier} G. H. Wannier, Phys. Rev. \textbf{79}, 357 (1950).

\bibitem{wal} M. H. Waldor, W. F. Wolff, and J. Zittartz, Z. Phys. B
\textbf{59}, 43 (1985).

\bibitem{uru} V. Urumov, J. Phys. A: Math. Gen. \textbf{35}, 7317
(2002).

\bibitem{moises} M. Rojas, O. Rojas, and S. M. de Souza, Phys. Rev. E
\textbf{86}, 051116 (2012).

\bibitem{phys-A-09} O. Rojas, J. S. Valverde, and S. M. de Souza,
Physica A \textbf{388}, 1419 (2009).

\bibitem{strecka-pla} J. Stre\v{c}ka, Phys. Lett. A \textbf{374}, 3718
(2010).

\bibitem{strecka-mixd} J. Stre\v{c}ka, L. \v{C}anov\'a, and M. Ja\v{s}\v{c}ur,
Phys. Rev. B \textbf{76}, 014413 (2007); A. Dakhama, Physica A
\textbf{252}, 225 (1998).

\bibitem{loh} Y. L. Loh, D. X. Yao, and E. W. Carlson, Phys. Rev. B
\textbf{77}, 134402 (2008).

\bibitem{strecka-triang} J. Stre\v{c}ka, L. \v{C}anov\'a, M. Ja\v{s}\v{c}ur,
and M. Hagiwara, Phys. Rev. B \textbf{78}, 024427 (2008).

\bibitem{our-4-6-latt} J. S. Valverde, O. Rojas, and S. M. de Souza,
Phys. Rev. E \textbf{79}, 041101 (2009).

\bibitem{ono} O. Rojas and S. M. de Souza, J. Phys. A: Math. Theor.
\textbf{44}, 245001 (2011).

\bibitem{Fan-wu} C. Fan and F. Y. Wu, Phys. Rev. B \textbf{2}, 723
(1970).

\bibitem{ch} T. C. Choy and R. J. Baxter, Phys. Lett. A \textbf{125},
365 (1987).

\bibitem{baxter-free-ferm} R. J. Baxter, Proc. R. Soc. London A
\textbf{404}, 1 (1986).

\bibitem{Lin} K. Y. Lin, J. Stat. Phys. \textbf{56}, 631 (1989).

\bibitem{Lin-Wu} K. Y. Lin and F. Y. Wu, J. Stat. Phys. \textbf{52},
669 (1988).

\bibitem{pseudo-souza-rojas} S. M. de Souza and O. Rojas, Solid State
Commun. \textbf{269}, 131 (2018).

\bibitem{pseudo-rojas-strecka} O. Rojas, J. Stre\v{c}ka, M. L. Lyra,
and S. M. de Souza, Phys. Rev. E \textbf{99}, 042117 (2019).
\bibitem{rojase} O.~Rojas, Braz. J. Phys. \textbf{50}, 675 (2020).

\bibitem{spc-crit} O. Rojas, Physica A \textbf{685}, 131295 (2026).

 \bibitem{Krinsky1972} S. Krinsky, Phys. Lett. A \textbf{39}, 169 (1972).
\bibitem{Suzuki1971} M. Suzuki, Prog. Theor. Phys. \textbf{46}, 1337 (1971).

\end{thebibliography}
\end{document}